\documentclass[pdflatex,sn-mathphys-num]{sn-jnl}

\usepackage{graphicx}
\usepackage{xspace, xcolor}
\usepackage{amsmath,amssymb,amsfonts}
\usepackage{amsthm}
\usepackage{booktabs}
\usepackage{algorithm}
\usepackage{algorithmicx}
\usepackage[noend]{algpseudocode}

\theoremstyle{thmstyleone}
\newtheorem{theorem}{Theorem}
\newtheorem{lemma}[theorem]{Lemma}
\newtheorem{corollary}[theorem]{Corollary}
\newtheorem{claim}[theorem]{Claim}
\theoremstyle{thmstylethree}
\newtheorem{definition}[theorem]{Definition}

\newcommand{\blocco}[1]{\medskip\noindent\textbf{#1. }}

\newcommand{\silbot}{${\sf SILBOT}$\xspace}     
\newcommand{\cont}{\sc{contracted}\xspace}      
\newcommand{\expd}{\sc{expanded}\xspace}        

\newcommand{\async}{$\mathcal{ASYNC}$}
\newcommand{\fcom}{$\mathcal{FCOM}$}
\newcommand{\lumi}{$\mathcal{LUMI}$} 

\newcommand{\lea}{\sc{LE}\xspace}
\newcommand{\qtbc}{\sc{QTBC}\xspace}
\newcommand{\qtmc}{\sc{QTMC}\xspace}

\newcommand\tab[1][.5cm]{\hspace*{#1}}               
\newcommand\halftab[1][.25cm]{\hspace*{#1}}          

\begin{document}

\title[Binary and Majority Consensus with Programmable Matter]{Binary and Majority Consensus with Programmable Matter}

\author[1]{\fnm{Giuseppe Antonio} \sur{Di Luna}}\email{diluna@diag.uniroma1.it}

\author[2]{\fnm{Alfredo} \sur{Navarra}}\email{alfredo.navarra@unipg.it}

\author[1]{\fnm{Francesco} \sur{Piselli}}\email{francesco.piselli@uniroma1.it}

\affil[1]{\orgname{Sapienza University of Rome}, \orgaddress{\city{Rome}, \country{Italy}}}

\affil[2]{\orgname{University of Perugia}, \orgaddress{\city{Perugia}, \country{Italy}}}

\abstract{In this paper, we study the consensus problem within  programmable matter under the {\silbot} model. We first consider binary consensus, where particles composing the matter must decide on one value among two possible initial choices. We then study majority consensus on two values, where particles must agree on the value that appears as the initial majority.

We focus on quiescently terminating algorithms, i.e., each particle can locally detect termination and, once terminated, is not required to perform any further action. This property is particularly relevant for composability, as it allows a terminated algorithm to be safely combined with subsequent distributed tasks.

Considering particles able to change their color but not to see it, we prove that quiescently terminating binary consensus cannot be solved when particles have fewer than four colors available. We then present a color-optimal quiescently terminating algorithm for binary consensus, using exactly four colors and terminating within an optimal number of epochs, with an epoch being the minimal time window within which each particle completes at least one activation cycle.

Finally, using only a constant number of colors, we provide an algorithm that enables {\silbot} particles to solve the majority consensus problem.}

\keywords{Programmable Matter, Consensus, Quiescent Termination, Asynchrony}

\maketitle

\section{Introduction}

The field of Programmable Matter (PM), first introduced in \cite{ToffoliM93}, envisions collections of smart particles capable of self-assembling to solve specific tasks, giving rise to physical matter that can effectively change shape or color and adapt to its environment.

This futuristic idea has motivated substantial research efforts, both from a systems perspective and in the development of theoretical models of such systems (\cite{DYKY22, dolev2016, EW13}).

On the theoretical side, a major research direction is the design of extremely simple models for programmable particles, with the goal of identifying the minimal set of capabilities required to solve fundamental tasks.
In this regard, the \emph{amoebot} model \cite{DGS15} has gained widespread acceptance within the distributed computing community. In amoebot, particles admit some memory and perform direct communications. To get rid of such assumptions, the {\silbot} model has been introduced \cite{DDDNP20}. In {\silbot}, particles are particularly restricted in their capabilities, e.g., they are oblivious about past events and silent.

Within the {\silbot} model, tasks such as leader election \cite{DDDNP20} and other fundamental coordination problems have been studied \cite{NP24sss,NPP25,NP23opodis}. In this paper, we focus on a class of tasks that has been surprisingly neglected in PM research: 
\emph{consensus}.
In fact, even though the problem has been solved in \cite{FPSD22} in the amoebot context, the specific model used there is an extension of the amoebot where particles form a reconfigurable circuit and they instantaneously transmit signals in synchronous rounds. The {\silbot} model is much weaker and operates under an asynchronous scheduler, thus motivating a dedicated study.

Specifically, we study two variants: \emph{binary consensus}, in which particles must decide on one value among the two possible proposal values, $0$ and $1$; and \emph{majority consensus}, in which particles must decide on the value proposed by the majority of the particles, again assuming two possible proposal values.

We argue that these two problems have important applications in the field of PM. Binary consensus naturally captures scenarios in which a collection of particles must agree on one of two possible actions, such as which algorithm to execute after the end of the current one. Majority consensus captures scenarios in which the system must infer a global decision from local observations, for instance determining whether a majority of particles detects a light source, a chemical signal, or a temperature above a given threshold.

\subsection{Consensus and its variants}
The consensus problem and its variants have been the subject of decades of research in distributed computing \cite{FischerLP85,LamportSP82,PeaseSL80}, and several textbooks devote entire sections to this fundamental problem \cite{AttiyaW04,Lynch96}. In the classical literature, the main challenge is typically fault tolerance: processes must reach agreement despite crashes, Byzantine behavior, message delays, or other forms of uncertainty.

In our setting, the source of difficulty is different. We do not primarily focus on failures; rather, the challenge comes from the interplay between asynchrony and the extremely limited capabilities of the computational entities. \silbot particles have only a constant number of colors, and hence only a constant number of local states, while also being able to move with only local visibility. 

A closely related line of work is that of population protocols \cite{AngluinADFP06}, which also studies systems of anonymous finite-state agents interacting through simple local rules. In that model, the majority problem has played a central role. The literature has focused on the trade-off between stabilization time and the number of states available to each agent \cite{AlistarhAEGR17,AlistarhAG18,BerenbrinkEFKKR21}.

In particular, fast exact-majority protocols in population protocols typically require a number of states that grows with the population size $n$: 
protocols with $\Theta(\log n)$ states can achieve polylogarithmic stabilization time \cite{AlistarhAG18,BerenbrinkEFKKR18}, while lower bounds show that, for protocols satisfying standard monotonicity and output-dominance assumptions, expected $O(n^{1-\Omega(1)})$ parallel-time stabilization requires $\Omega(\log n)$ states \cite{AlistarhAG18}.

This contrasts with the \silbot setting studied in this paper, where we aim to solve consensus-type tasks with only a constant number of colors in a geometric programmable-matter model.

\subsection{Contributions}
We study consensus in the \silbot model on an infinite triangular grid embedded in the plane, starting from connected, initial configurations where each of the total $k$ particles in the system 
represents one of the two input colors $c_0$ and $c_1$. To the best of our knowledge, this is the first work solving consensus problems in PM under an asynchronous scheduler.

We focus on \emph{quiescently terminating} algorithms: an execution quiescently terminates when every particle has explicitly reached a terminal state, no particle changes color or physical state afterwards, 
and each particle's  neighborhood remains stable after its termination. This condition allows particles to safely start another task after consensus has been solved. 

We first prove that in the \silbot model, where particles can see 
the colors of the particles in their visibility range of two hops distance but not their own, binary consensus and majority consensus cannot be solved with quiescent termination using only three colors, including the two input colors $c_0$ and $c_1$. 

We then present {\qtbc}, a quiescently terminating binary consensus algorithm in the stronger version inspired by Atomic Commitment, where a single particle initially colored $c_1$ forces the decision $c_1$, that uses four total colors, proving that it is color-optimal. The running time of {\qtbc} is $\Theta(k)$ epochs, where an epoch is the minimal time window within which each particle has completed an activation at least once, and its terminal configuration is monochromatic.
In {\qtbc} we only require particles to be able to see the colors of the particles in their visibility range, and not their own ({\fcom} model). 
For {\qtbc}, we assume that the system is composed of at least two particles, since consensus among a single particle is meaningless.

For majority consensus, we propose a quiescently terminating algorithm {\qtmc} that requires chirality, i.e., a common handedness, and only a constant number of colors (specifically $23$), with particles able to see the colors of the particles in their visibility range and their own.
 
The algorithm decides the majority color when a majority exists and a special value in case of tie. 
The temporal cost of the algorithm is $O(k^2d)$, 
with $d \leq k$ being the length of the longest simple  path in the initial configuration ($d=1$ if $k=1$).

\subsection{Outline}

In the next section, we present the {\silbot} model and a high-level description of the strategies we used to solve Binary Consensus (BC) and Majority Consensus (MC). In Section \ref{sec:LEandIMP}, we provide impossibility results for our problems and introduce an algorithm solving the Leader Election problem, that will be later used as a subroutine to solve BC and MC. In Sections \ref{sec:BC} and \ref{sec:MC}, we present our resolution strategies to solve BC and MC, respectively, along with their correctness proofs. Finally, in Section \ref{sec:concl}, we present different possibilities to be explored further in future works. 

The pseudocode of the algorithms used to solve BC is reported in Sections~\ref{sec:lea} and~\ref{sec:BCquiescentgalgo}, while a table summarizing the colors used by the proposed algorithm for MC resolution is given in Section~\ref{sec:MC}, and the corresponding pseudocode in Section~\ref{sec:MCpseudocode}.

\section{Preliminaries} \label{sec:preliminaries}
In this section, we present the {\silbot} model, some basic terminology, the problems considered, and a high-level description of our algorithms.

\subsection{SILBOT Model} \label{sec:model}

\blocco{Operational Environment}The system is composed of an infinite triangular grid embedded in the plane. Each vertex has six 
incident edges, and can be occupied by at most one particle at a time. In the considered system, there are $k$ particles, living and operating on the vertices and the edges of the grid.

\begin{figure}[ht]
    \centering
    \includegraphics[width=0.35\linewidth]{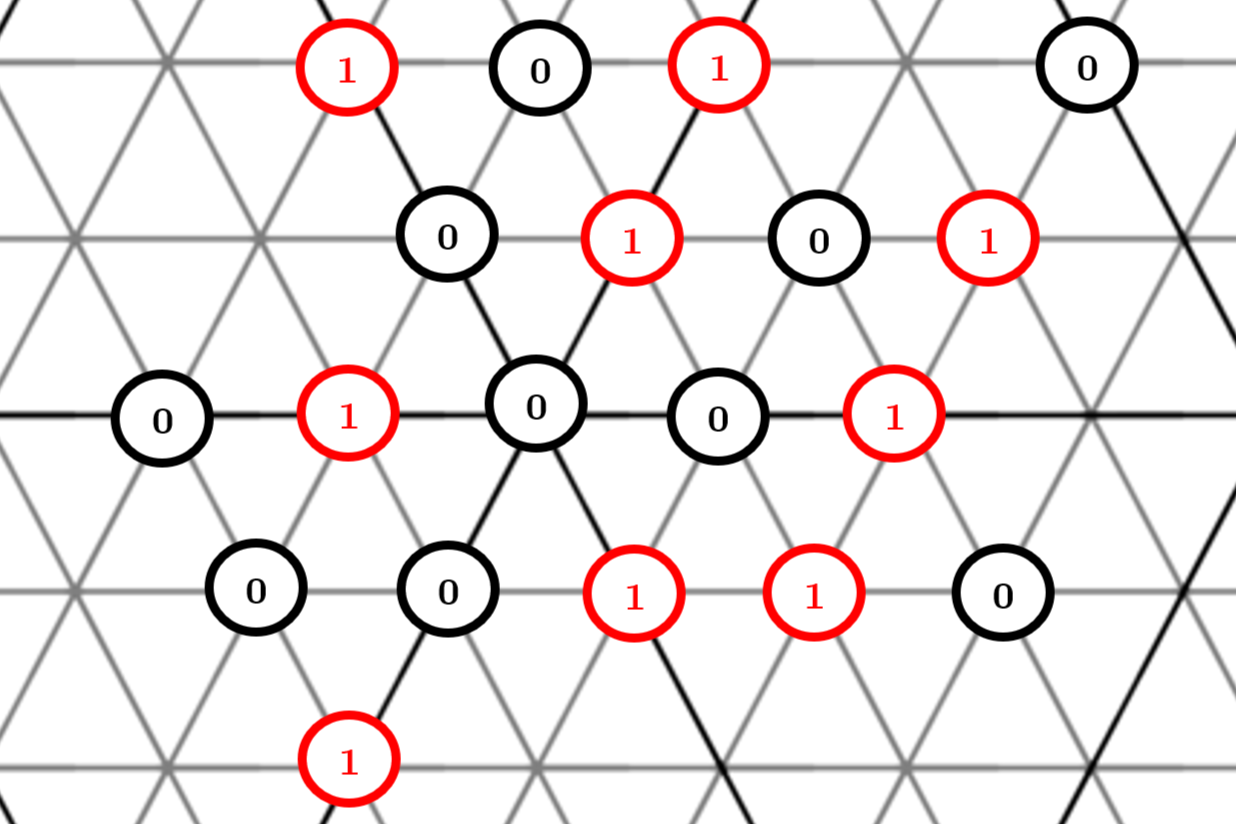} 
    \hspace{0.05\linewidth}
    \includegraphics[width=0.35\linewidth]{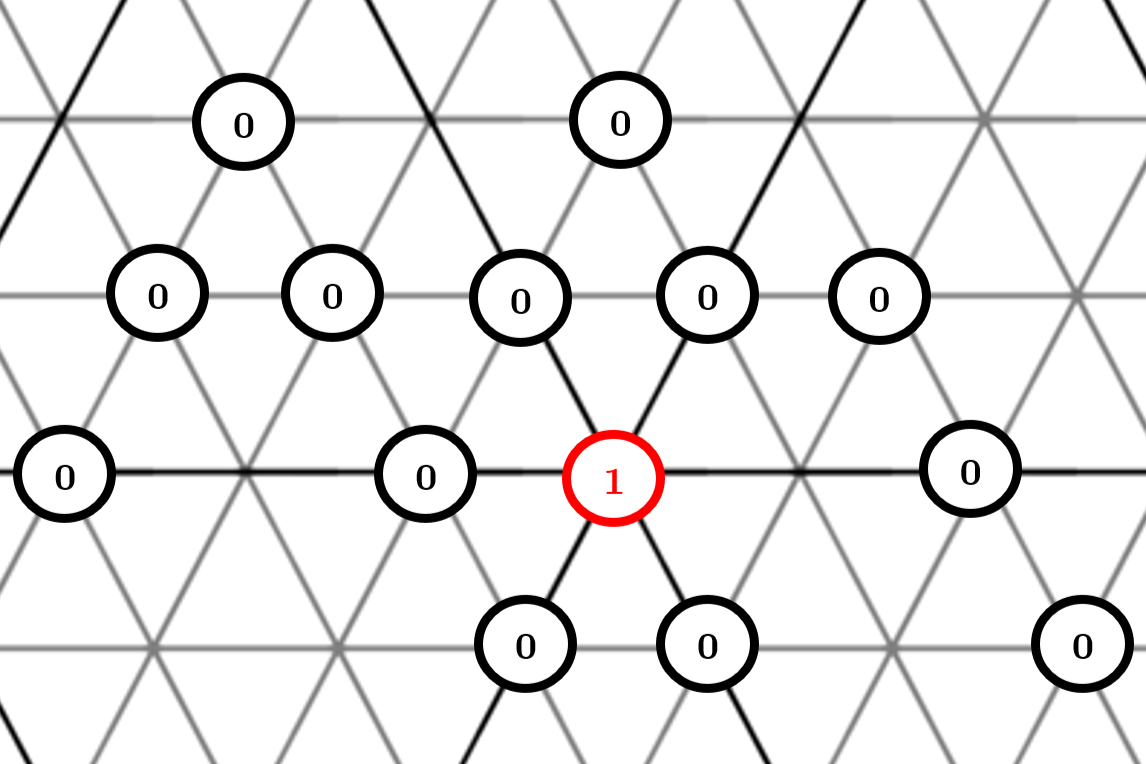}
    \caption{Examples of initial configurations with all {\cont} and connected particles which are colored $c_0$ or $c_1$, with the colors represented inside the particles simply by $0$ or $1$, respectively.}
    \label{fig:init}
\end{figure}

\begin{figure}[ht]
    \centering
    \includegraphics[width=0.35\linewidth]{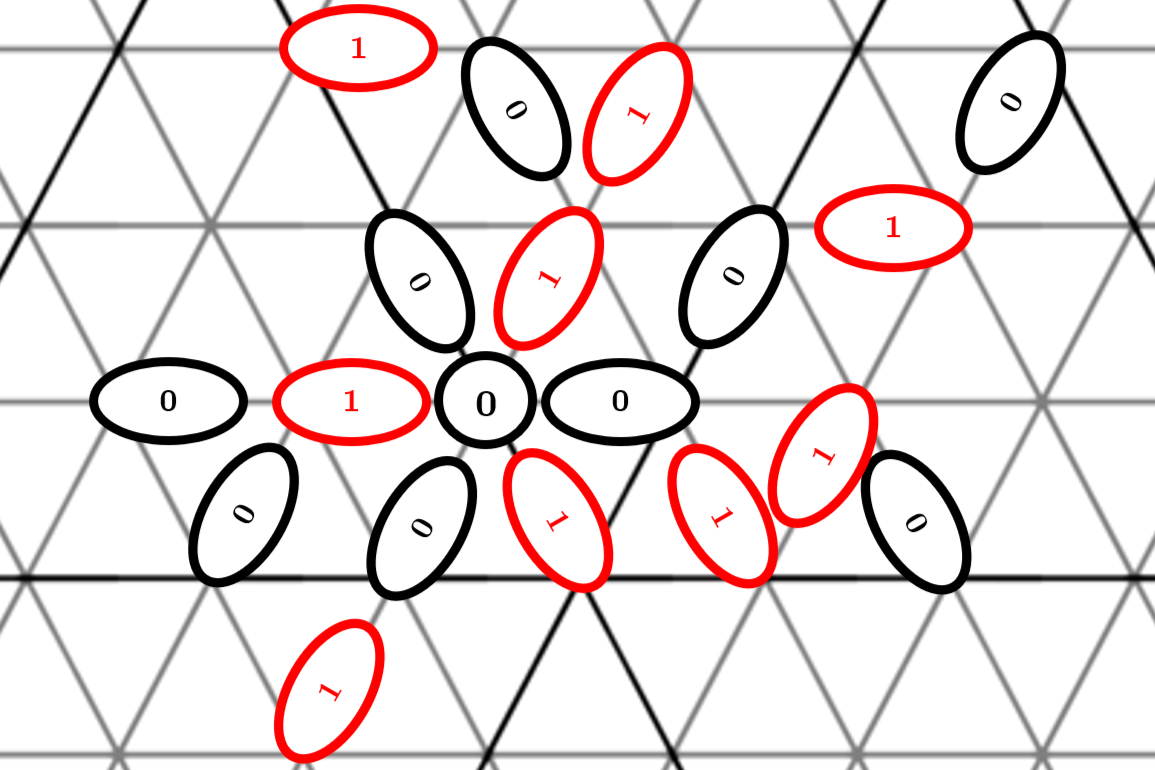} 
    \hspace{0.05\linewidth}
    \includegraphics[width=0.35\linewidth]{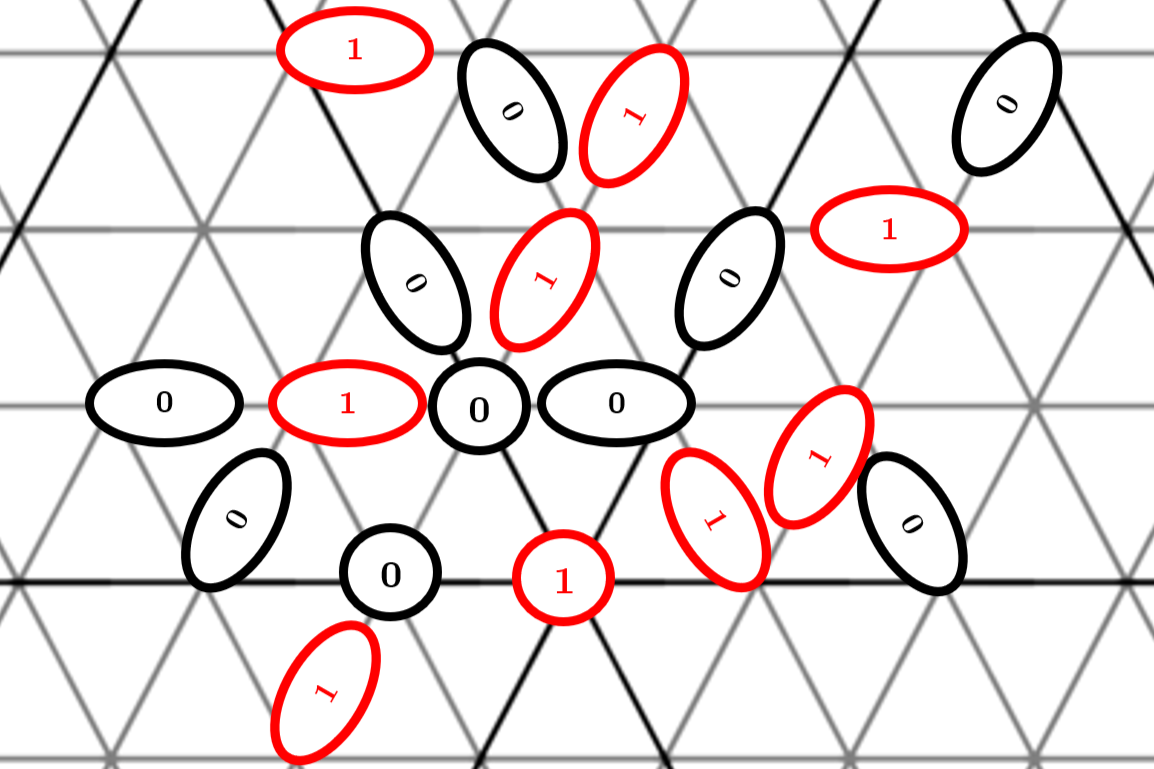}
    \caption{From the configuration in Fig.~\ref{fig:init} \emph{left}, executing Algorithm {\lea}, one (\emph{left}) or three (\emph{right}) leader(s) can be elected. The leader(s) is (are) the only {\cont} particle(s) remaining, all the others are {\expd}.}
    \label{fig:lead}
\end{figure}

\blocco{Particles}In {\silbot}, each particle is an automaton admitting two states, {\cont} or {\expd}: in the former, a particle occupies one single 
vertex, whereas in the latter a particle occupies one vertex and one of its adjacent edges;
thus, in any state, a particle always occupies one single vertex (see Figs.~\ref{fig:init} and \ref{fig:lead}). 

Thanks to the particles being programmable matter, in this work we also exploit their capability of changing their physical color. 
To formally do so, we will adapt two models of luminous robots which are: the {\fcom} model \cite{FSVY16}, where each particle can only see the colors of particles in its visibility range but not its own, and the stronger {\lumi} model \cite{FPSY16}, where each particle can see both its own color and the color of the particles in its visibility range.
In both the adapted models, each particle will be able to change its physical color (not a light), selecting it from a set containing a constant number of colors, and it will be able to see the color of all the particles in its visibility range. Moreover, each color is persistent, meaning that it can only be changed by an action made by a particle and does not reset automatically. In what follows, when needed, we will refer to a particle $p$'s color by $p.c$.

The particles' visibility range is limited to two-hops: if a particle occupies a 
vertex $u$, then it can see the neighbors of $u$ and the neighbors of the neighbors of $u$. Moreover, each particle is able to determine if a vertex $v$ is
occupied by a {\cont} or {\expd} particle. In case a particle $p$ sees another particle $p'$ {\expd}, it can see the vertex $v$ where $p'$ is {\expd} toward, only if $v$ is in $p$'s visibility range.

In what follows, we denote by $N(p)$, the set of six vertices adjacent to 
$p$,  with $N_2(p)$, the set of $18$ vertices visible to $p$, with $G(N(p))$ we denote the subgraph induced by $p$'s occupied neighbors, and when we want to specify the type of vertices, we denote by $N(p,C)$ the neighbors of 
$p$ which are occupied by {\cont} particles, and by $N_2(p,C)$ the vertices of $N_2(p)$ occupied by {\cont} particles.

\blocco{Orientation}In the original {\silbot} model, no assumptions are made 
regarding the orientation of the particles. In this work, only when solving the 
majority consensus problem in Section \ref{sec:MC}, we add the chirality 
property,
 i.e., the particles will 
share the knowledge on the clockwise and counterclockwise directions.

\blocco{Configuration, Movement and Connectivity}Any positioning of {\cont} or {\expd} particles that includes all the $k$ particles in the system with any color is called a \emph{configuration}. Moreover, we call a \emph{hole} a connected subset of unoccupied vertices, completely surrounded by particles.

In order to move to a neighboring vertex $v$, a {\cont} particle $p$ occupying a vertex 
$u$, has to change its state to {\expd}, and occupy the edge $(u,v)$. If $v$ is not 
occupied by other particles, then at its next activation, $p$ completes its movement by 
contracting onto vertex $v$; otherwise, $p$ remains {\expd} until $v$ becomes empty 
(i.e., not occupied by any particles); at that point $p$ autonomously contracts onto $v$. A very important characteristic of the {\silbot} 
model is the \emph{Commitment Property: If a particle $p$ commits itself into expanding 
from a vertex $u$ to a vertex $v$, then it will only be able to contract onto vertex $v$ 
when this becomes empty; $p$ cannot contract back onto $u$ revoking its expansion}. 
Moreover, as previously stated, the particles can change their physical color, other 
than their physical state. Whenever the designed algorithm makes the activated particle 
expand and change color, this is done without any delays: no other particle will be able 
to see a particle in-between the change of color and the expansion. Moreover, if a particle decides to change its color and expand, but its expansion is prevented by the adversary (i.e., another particle expands along the same edge), then the particle neither expands nor changes its color.

In Section \ref{sec:pre}, we will motivate the removal of the commitment property to solve our consensus problems, and the addition of the capability of contracting back on the vertex from where they expanded.

Motivated by the limited visibility of the particles, we need the following:

\begin{definition}[Connected and Initial Configuration]\label{def:connected}
    A configuration is said to be \emph{connected}, if the set of vertices occupied by the particles forms a connected sub-graph of the grid. A configuration is said to be \emph{initial}, if it is connected, all the particles are {\cont},  and there are no holes.
\end{definition}

\blocco{Scheduler and Epochs}The particles are activated by an \emph{adversarial} scheduler that decides which particle to
activate and when. The \emph{fairness} assumption is included: each particle must be activated infinitely often in any 
execution of the system. Once a particle gets activated, it 
deterministically computes which action to execute but there 
can be arbitrarily finite delays between the computation and 
the actual execution. In other words, all the operations 
performed by the particles are \emph{non-atomic}. This type of 
scheduling is reminiscent of the so-called {\async} scheduler 
for mobile and oblivious robots (see, e.g.~\cite{KKN10}).

Moreover, whenever two particles decide to expand toward each other (i.e., along the same edge), the adversary decides which particle is able to become {\expd}, whereas the other remains {\cont}. Similarly, if two particles expand toward the same vertex $v$, along two different edges, if they get activated at the same time, the adversary decides which particle is able to contract onto $v$, whereas the other remains {\expd}. 

The time in the system is measured in \emph{epochs}: starting from any initial configuration, the first epoch starts when the first particle is activated, and it ends when all the particles have completed an activation at least once. Then, the second epoch starts. Because of the asynchronous scheduler, this implies that each epoch may have a different and unpredictable duration, but nonetheless finite. 

\blocco{Algorithm Termination Classification}Due to the asynchrony of the {\silbot}, it is possible that the algorithm can \emph{finish} in different ways. We classify the algorithms into three types, in increasing order of termination strength:

\begin{definition}[Stabilization] \label{def:stabilization}
    A particle stabilizes at time $t$ if it does not change its color or state after time $t$. An algorithm is stabilizing if it guarantees that all particles stabilize, eventually.
\end{definition}

\begin{definition}[Termination] \label{def:termination}
    A particle terminates at time $t$ if it consciously realizes termination at time $t$. After realizing termination, regardless of changes of its neighborhood, the particle 
    can no longer change its 
    color or state.
    An algorithm is terminating if it guarantees that all particles  terminate, eventually.
\end{definition}

\begin{definition}[Standard Quiescent Termination] \label{def:standardquiescenttermination}
    A particle standard quiescently terminates at time $t$ if it terminates at time $t$, and its 
    neighboring particles do not change color or state thereafter.
    An algorithm is standard quiescently terminating if it guarantees that all particles standard quiescently terminate, eventually.
\end{definition}

Notice that if at a time $t$ a particle $p$ declares termination, as usually happens in distributed systems and because of the asynchrony in {\silbot}, particles cannot know that all the particles in the system have quiescently terminated. Nonetheless, as per Def.~\ref{def:standardquiescenttermination}, they are sure that they terminated and that their neighbors will not change color or state thereafter.

In this work, we aim to design quiescently terminating algorithms for the {\silbot} in order to be able to safely execute another task after the first one, which solves the requested problem. 
Notice that in {\silbot}, an initial configuration requires only {\cont} particles, thus a quiescently terminating algorithm for this model requires this specific terminating condition as well. From hereon, with Quiescent Termination, we refer to the following definition:

\begin{definition}[Quiescent Termination] \label{def:quiescenttermination}
    An algorithm is Quiescently Terminating if it guarantees that all particles standard quiescently terminate, eventually, and that they are all {\cont}.
\end{definition}

\subsection{Problem Definitions} \label{sec:problems}

Here we define the two problems that we are going to solve, starting with the
\emph{Binary Consensus} (BC) and followed by the \emph{Majority Consensus} (MC).

\begin{definition}[Binary Consensus] \label{def:bc}
    Given a set of $k$ particles and two colors $c_0$ and $c_1$,
    in the initial configuration each particle starts with a color $c_i$ with $i = 0,1$.
    To achieve consensus, all the particles must finish deciding the same color. In particular, if they all are initially colored $c_0$, then they all must decide color $c_0$; if they all are initially colored $c_1$, then they all must decide color $c_1$; in all the other cases they all must decide one color between $c_0$ and $c_1$.
\end{definition}

\begin{definition}[Majority Consensus] \label{def:mc}
    Given a set of $k$ particles and two colors $c_0$ and $c_1$, 
    in the initial configuration each particle starts with a color $c_i$ with $i = 0,1$. To achieve consensus, all the particles must finish deciding the color that was  in majority in the initial configuration. 
    All the particles finish deciding a third color if and only if in the initial configuration
    the cardinality of particles
    colored $c_0$ is equal to the cardinality of particles colored $c_1$.
\end{definition}

More generally, to solve the consensus problems, particles must agree on the same color (\emph{agreement}), but the agreed color must be one of the two given in input (\emph{validity}), i.e., $c_0$ or $c_1$, or for the MC one of the three possible colors.
Finally, to terminate each particle must decide the agreed-on color (\emph{termination}).

In Section \ref{sec:LEandIMP}, we will prove that to solve the BC  in {\silbot} under {\fcom}
not even $3$ colors are enough, thus the validity property must be relaxed. 

Moreover, in this work we solve the following stronger version of BC, inspired by the so-called Atomic Commitment (see, e.g., \cite{CBSSWZ03}) where, applied to our case, if at 
least one particle is initially colored $c_1$, then they all must decide $c_1$; if 
they are initially all $c_0$ or all $c_1$, then they all decide those respective values ``as 
usual''. In other words, the particles must decide $c_0$ if and only if they are all initially colored $c_0$. Clearly, any solution to this version also solves the BC as in Definition~\ref{def:bc}. In what follows, unless differently specified, with BC we refer to this Atomic Commitment version, and all our results on BC, including the lower bound on the number of epochs, are stated for it. In particular, in our algorithm for BC, the decision $c_0$ is represented by color $c_2$, and the decision $c_1$ by color $c_3$.

This is due to the fact that our particles can only implicitly communicate by changing 
colors, thus they cannot share other types of knowledge and can only rely on such visible 
information. For those reasons, also for MC the validity property is relaxed 
by solving the problem deciding a color from a slightly larger finite set of colors.

\subsection{High-Level Algorithmic Ideas} \label{sec:algoverview}

Our algorithms use as a sub-routine the Leader Election algorithm proposed in \cite{DDDNP20}, which is 
based on an erosion process.  Boundary particles locally recognize that they can safely expand toward an inner 
neighbor without disconnecting the configuration.  As this process repeats, most particles become {\expd} toward a 
particle that is closer to the remaining core.  The particles that cannot be eroded are left {\cont} and are 
interpreted as the elected leaders.  Depending on the execution, the algorithm elects either one, two, or three 
mutually adjacent leaders. The edges occupied by {\expd} particles during the erosion process define one or more trees (rooted at the leaders), 
and these trees become the `communication' backbone used later to aggregate values or propagate decisions.

\subsubsection{Stabilizing Binary Consensus}
The basic binary consensus idea is the monotone propagation of color $c_1$.  If a particle ever sees a neighbor colored 
$c_1$, it changes its own color to $c_1$.  Therefore, if at least one $c_1$ exists initially, fairness and 
connectivity imply that the color eventually reaches every particle.  If no $c_1$ exists initially, then no particle 
creates it, and all particles remain colored $c_0$.  This gives a simple stabilizing solution: eventually the whole 
configuration has one stable color.  However, this strategy does not provide quiescent termination, because a 
particle that still sees only $c_0$ cannot locally know whether $c_1$ is absent globally or simply has not reached 
it yet.

\subsubsection{Quiescently Terminating Binary Consensus (QTBC)}

Algorithm {\qtbc} adds a third color $c_2$ and a fourth one $c_3$ and combines the monotone $c_1$ propagation with 
leader election.  If an initial $c_1$ is present, the intended behavior is that $c_1$ acts as an alarm and 
eventually dominates the entire configuration. 
In fact, if an activated particle sees a particle colored $c_1$ or $c_3$ in its visibility range, then it changes color to $c_3$;
then, when a particle sees all 
its neighbors colored $c_3$, it declares termination. 
If all particles start as $c_0$, the leader election process can 
complete; 
an elected leader having at least one {\expd} neighbor then switches to $c_2$, which is propagated backward through 
the configuration as a certificate for deciding the all-$c_0$ case (if the particles are only two or three mutually adjacent ones, one of them first expands, in order to provide such a neighbor). A particle terminates only after it sees that all 
its neighbors have adopted the same terminal color, and an {\expd} particle first back-contracts before 
stopping.  Thus the final configuration is intended to be composed of particles {\cont}, monochromatic, and ready 
for a subsequent task.

\subsubsection{Quiescently Terminating Majority Consensus (QTMC)}
Algorithm {\qtmc} uses the leader election forest as an aggregation tree. Thanks to the use of colors, if two leaders are elected, we are able to activate those particles once more, making one of the two expand toward the other, and operate with only one leader. Thus we proceed only with the one or three leaders cases. Each particle initially represents 
one color, either $c_0$ or $c_1$.  Since particles have no means to count the two populations explicitly, the goal will be to preserve the sign of 
their difference while locally annihilating pairs of particles with different colors. The subtree computation relies on three local operations.  A 
\emph{cancellation} operation matches a father and a child that represent opposite colors and turns both contributions into 
$null$.  A \emph{passing} operation moves the active comparison from a father to a child with the same represented color, 
allowing the computation to continue deeper in the subtree.  A \emph{switch} operation exchanges a $null$ color with a child that has a non-$null$ color, pushing the cancelled mass toward the leaves and bringing surviving information  (i.e., non-$null$ colors) toward the root(s).

\paragraph{Ordering, Leader Resolution, and Propagation in QTMC}

The local operations of {\qtmc} are organized so that, at any moment, the computation advances through a single (or a couple, but involving $4$ different particles) active 
parent-child interaction.  A leader initiates this ``flow'' by selecting one of its children 
and expanding toward it; after the 
corresponding cancellation, passing, or switch operation has been completed, 
the computation can move to another child or to 
another part of the tree.  Thus, the algorithm does not compute the majority by inspecting an entire subtree at once, but 
by reducing the subtree through a sequence of local interactions that preserve the residual majority information.

As parts of the tree finish their local computation, they are marked with ending colors summarizing the 
residual contribution of the completed subtree.
Once the aggregation 
reaches a root, the leader has a local representation of the residual value of its tree. The actual information only provides which color is present as a majority in the subtree, not the exact number of particles left with the same color. In fact, other operations may be necessary on each of the already processed subtrees.

In case there are three leaders elected, the 
same cancellation idea is applied also at the leader level to confront their residual values, and the $null$ colors are pushed again toward the leaves.  

The final phase then propagates 
the resulting decision through the configuration: particles copy the terminal decision color, restore a {\cont} state 
when necessary, and quiescently terminate only after their local neighborhood is consistent with the final decision.

\section{Impossibility and Leader Election Algorithm} \label{sec:LEandIMP}

In this section, we first provide an impossibility claim, holding for both the binary and the majority consensus problems within {\silbot} and {\fcom} when just three colors are available to the particles. This result motivates the addition of a new action to the model, which we will call \emph{back-contraction}. Then, we describe an algorithm introduced in \cite{DDDNP20} for the Leader Election problem in {\silbot} that will be later exploited as a subroutine for the resolution of our consensus problems when more colors (yet a constant number) are available.

\subsection{Three Colors Impossibility} \label{sec:pre}

\begin{claim} \label{cla:imp2col}
    It is impossible to solve the binary or majority Consensus problems quiescently terminating if there are only three colors available, 
    under the {\fcom}
    model.
\end{claim}

\begin{proof}
    Considering the binary consensus problem, to have a quiescently terminating algorithm, all the particles must eventually be {\cont} and with the same color represented. Other than the two possible initial colors, at the end the particles must have a color representing each of the two possible outcomes, thus at least two more colors are needed to solve the problem. Recall that, under {\fcom}, a particle cannot see its own color, hence it cannot rely on it to express the decision. In fact, the decisions cannot be represented by the input colors. Termination is explicitly declared by each particle, but it is not visible to the other particles, which only see colors and states: to declare termination, a particle $p$ must be sure that its neighbors will not change color or state thereafter. If a decision were represented by an input color, say $c_1$, a neighbor $q$ of $p$ colored $c_1$ could be a particle that has already decided, or a particle initially colored $c_1$ that, not seeing its own color under {\fcom}, has computed an action as a particle colored $c_0$ would do (e.g., an expansion), whose execution has been delayed by the adversary. Since the two cases are indistinguishable for $p$, it could never safely declare termination. Similarly, a terminal configuration colored only with input colors would be indistinguishable from an initial one. Notice also that movements toward empty vertices do not help: at the end of any such movement all the particles are again {\cont} and colored with the input colors, i.e., the configuration could be an initial one, hence such movements do not allow the particles to aggregate information on the initial configuration.

    The same argument applies to majority consensus where establishing a majority color surely requires at least the same amount of information to encode. Therefore, three colors are likewise insufficient for quiescent termination.
\end{proof}

From the above result, we can also observe that in order to solve the two problems, the particles must execute some operations to reach a terminal configuration. In order to do so without increasing the number of colors used, they can only change state, i.e., expand. 

This could make the particles finish {\expd}, from where they cannot change state because of the 
commitment property of the {\silbot}. 
In what follows, we aim to obtain quiescently terminating algorithms for {\silbot} as per Def.~\ref{def:quiescenttermination}, i.e., 
we want each particle to be able to execute a different task after the initial problem has been solved. For those 
reasons, we choose to add an action to the particles called \emph{back-contraction: 
any {\expd} particle is also able to contract back on its occupied vertex}. This addition seems natural for this context, since to obtain a ``new'' initial configuration, all the particles must be {\cont}. A similar requirement was also outlined in~\cite{DDDNP20}, where the Leader Election problem required additional capabilities to the particles in order to make the problem's resolution useful for subsequent activities by means of the elected leader(s), which would otherwise remain stuck in its (their) state.

Nonetheless, notice that by the arguments given in the proof of Claim \ref{cla:imp2col}, even adding the back-contraction to a $3$-color system would not help since all the combinations of states and colors are already used to let the two possible pieces of information flow through the system. Thus, we have the following:

\begin{corollary} \label{coro:2impback}
     Under {\silbot}, it is impossible to solve the binary or majority consensus problems quiescently terminating if there are only three colors available, 
     under the {\fcom} model, even assuming
      the back-contraction.
\end{corollary}

\subsection{Leader Election Algorithm} \label{sec:lea}

In this section, we briefly explain 
the Leader Election algorithm ({\lea}), first introduced in  \cite{DDDNP20} to solve the \emph{Leader Election} problem. The pseudocode of Algorithm {\lea} is provided in Algo.~\ref{algo:leader}.

With algorithm {\lea} particles under {\silbot} are able to elect one, two, or three leaders, depending on the activation 
schedule and the initial configuration. The leader(s) will be the only particle(s) in the final configuration 
remaining {\cont}, whereas all the non-leader ones are {\expd}. Exploiting the colors, in Section \ref{sec:MC}, if two leaders are elected we will activate again the leaders and obtain a single one by making them try to expand toward each other. In what follows, we denote by $\Pi$ the 
set of connected configurations with only one, two, or 
three {\cont} particles such that the vertices 
occupied by the {\cont} particles induce a complete 
graph. A {\cont} particle $p$ is an elected leader 
if the {\cont} particles in its visibility range, 
together with $p$, form a configuration in $\Pi$, i.e., 
if $G(N_2(p,C) \cup N(p,C) \cup \{p\}) \in \Pi$.

\begin{algorithm}[htbp]
\caption{Leader Election ({\lea}) \label{algo:leader}}
\begin{algorithmic}[1]
{\footnotesize
\Require{A {\cont} particle $p$.}
\Ensure{Leader Election.}
		\If{$G(N(p,C))$ is connected 
        $\wedge$ $G(N_2(p,C)$ $\cup$ $N(p,C)$ 
        $\cup$ $\{p\})$ $\notin$ $\Pi$} \label{algo:lea1}
			\If{$N(p,C) = \{q\}$ or $\{q,r\}$}
				$p$ expands along $(p,q)$;
			\EndIf
			\If{$N(p,C) = \{r,q,s\}$, with $q$ being between $r$ and $s$}
                \If{$|N(r,C)| >2$ $\wedge$ $|N(q,C)| > 3$  
						$\wedge $ $|N(s,C)| > 2$}
						 $p$ expands along $(p,q)$;
					  \EndIf
                \EndIf
            \EndIf
}
\end{algorithmic}
\end{algorithm}

The proposed strategy mimics the so-called \emph{erosion} process, where the first particles able to expand are on 
the border of the configuration and they do so toward their inner neighbors. 
Such algorithm operates in $O(k)$ epochs, with $k$ being the number of particles in the system, as proven in~\cite{DDDNP20} (cf. Property P$3$ of Section $3$ therein).

\section{Binary Consensus} \label{sec:BC}

To solve the BC problem, in this section we operate under {\silbot} and the {\fcom} model: particles can see the color of the particles within their visibility range, but not their own. Moreover, we assume $k \geq 2$, since consensus among a single particle is meaningless. We say that a particle $p$ \emph{sees a small configuration} if $p$ and the particles in its visibility range, regardless of their state, are at most three and mutually adjacent. Since the configuration is connected and particles never change their positions in our algorithm (expansions are only toward occupied vertices), a particle sees a small configuration if and only if the initial configuration is in $\Pi$, i.e., it is composed of two or three mutually adjacent particles.

\subsection{Stabilizing Strategy} \label{sec:BCstabilizingalgo}
We first provide a very simple yet effective 
stabilizing strategy that achieves binary consensus with all $k$ particles remaining {\cont}.
The rule for the activated particle is the following: \emph{if you see a neighbor with color $c_1$, then you change color to $c_1$.} Notice that if no particle is initially colored $c_1$, then all the particles remain colored $c_0$. 

Trivially this strategy is stabilizing at some time $t$, because if there is at least one particle in the 
initial configuration with color $c_1$, then surely at least one other particle once activated sees this color 
and changes its own to $c_1$. Since any initial configuration is connected as per Def.~\ref{def:connected}, 
this change of color eventually propagates to the entire configuration in at most $O(k)$ epochs. 
Depending on the activation schedule, at time $t$ all the particles will have color $c_1$ and continue to color themselves in such a way whenever 
activated, thus actually 
not \emph{changing} their color anymore and achieving stabilization.

\subsection{Quiescently Terminating Algorithm} \label{sec:BCquiescentgalgo}

Following the results of Claim \ref{cla:imp2col} and Corollary \ref{coro:2impback}, we add a third color $c_2$ and a fourth one $c_3$ in the system, that will be used by the particles to decide on the same 
color and quiescently terminate. 

\begin{figure}[ht]
    \centering
    \includegraphics[width=0.35\linewidth]{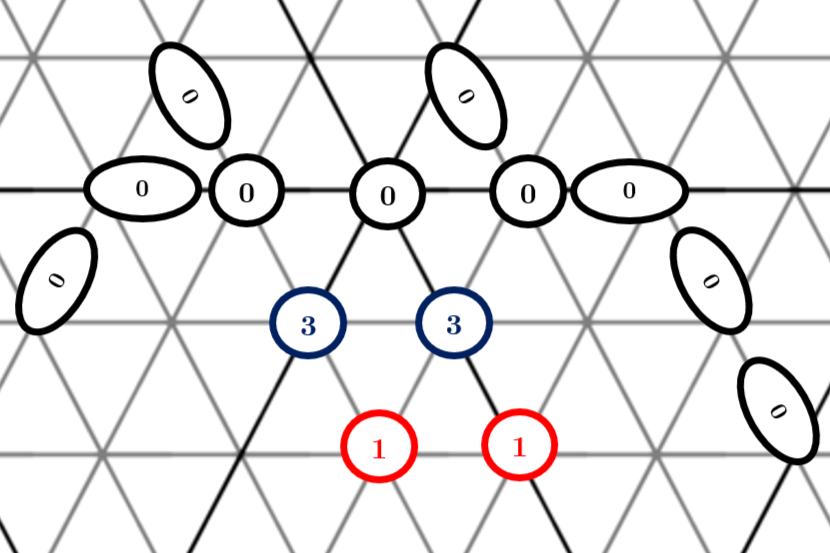} 
    \hspace{0.05\linewidth}
    \includegraphics[width=0.35\linewidth]{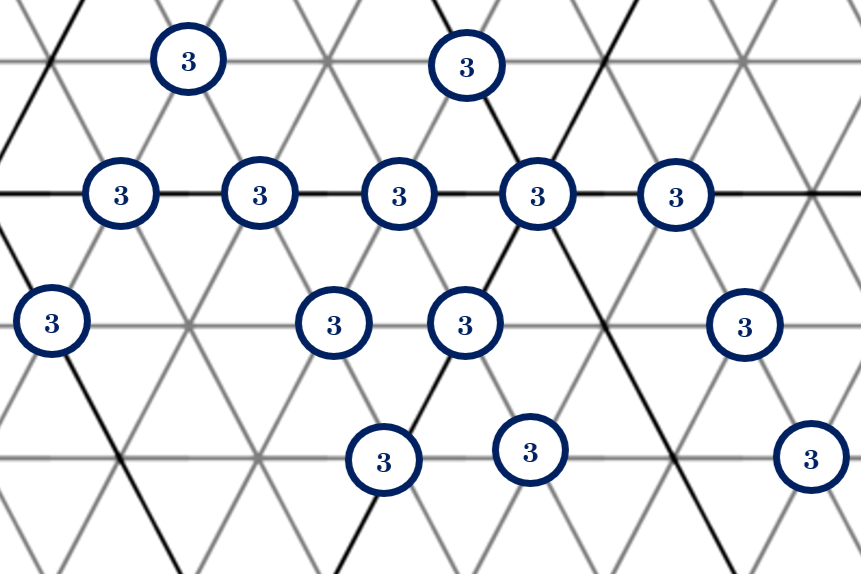}
    \caption{\emph{left}) starting from an initial configuration with at least one particle colored $c_1$, 
    the particles within distance two from such particle start to color themselves $c_3$ once activated;
    \emph{right}) all the particles gradually color themselves $c_3$.}
    \label{fig:bin2}
\end{figure}

Our algorithm, called Quiescently Terminating Binary Consensus ({\qtbc}) and presented in Algo.~\ref{algo:BC}, operates as follows: if there is at least one particle 
colored $c_1$ in the initial configuration, then this 
will make color $c_3$ propagate to all the particles in 
the system, regardless of their state or color. In 
other words, if upon activation a particle $p$ sees a 
particle colored $c_1$ or $c_3$ in its visibility 
range, it colors itself $c_3$, and back-contracts if it 
was {\expd}. Notice that $p$ looks for such colors in 
its whole visibility range, and not only among its 
neighbors: since particles cannot see their own color, 
a particle colored $c_1$ could execute Algorithm {\lea} 
as the others before being noticed by any of its 
neighbors, and checking the colors at distance two 
guarantees that such a particle is always noticed by 
the leader(s) (see the proof of 
Theorem~\ref{th:QTBCcorrect}). Finally, when a particle 
sees all its neighbors colored $c_3$ and contracted 
(see Fig.~\ref{fig:bin2}), it can declare quiescent 
termination, because a {\cont} particle colored $c_3$ 
never changes color nor state according to 
Algo.~\ref{algo:BC}.

\begin{algorithm}[htbp]
\caption{Quiescently Terminating Binary Consensus (QTBC)} \label{algo:BC}
\begin{algorithmic}[1]
{\footnotesize
\Require{A particle $p$.}
\Ensure{Action to be taken by particle $p$.}\\
Let $p.c$ be $p$'s color, not visible to $p$;
		  \If{$\exists~x \in N_2(p)$: $x.c$ $\in \{c_1,c_3\}$}\label{qtbc:line2}
            \\ \tab $p.c \gets c_3$; \label{qtbc:line3}
            \If{$p$ is {\expd}} 
                    \\ \tab \tab $p$ back-contracts;\label{qtbc:line5}\EndIf
			\If{$\forall ~x \in N(p)$, $x.c=c_3$ $and$ $x$ $is$ {\cont}} 
			     $p$ realizes termination; \label{qtbc:line6}
            \EndIf
        \ElsIf{(($p$ is an elected leader $or$ $p$ sees a small configuration) $and$ $\exists\, x \in N(p) : x$ is {\expd}) $or$ \halftab $\exists\, x \in N(p) : x.c = c_2$}    \label{qtbc:line7}

            \\ \tab $p.c \gets c_2$; \label{qtbc:line8}
            \If{$p$ is {\expd}} 
                \\\tab \tab $p$ back-contracts; \label{qtbc:line10}
            \EndIf
			\If{$\forall ~x \in N(p)$, $x.c=c_2$ $and$ $x$ $is$ {\cont}} 
                 $p$ realizes termination; \label{qtbc:line11}
            \EndIf 
        \ElsIf{$p$ is {\cont} $and$ $p$ sees a small configuration $and$ no particle in $N_2(p)$ is {\expd}} $p$ expands toward one of its neighbors; \label{qtbc:line12new}
        \Else{} $p$ executes Leader Election Algorithm; \label{qtbc:line12}     
	    \EndIf
        
}

\end{algorithmic}
\end{algorithm}

If instead $p$ sees no particle colored $c_1$ or $c_3$ 
in its visibility range, it operates following 
algorithm {\lea} (Algorithm \ref{algo:leader}). Once 
elected, a leader changes its color to $c_2$ only if it 
has at least one {\expd} neighbor, manifesting that 
there were no $c_1$ particles in the system: in fact, 
such a neighbor saw the leader's color before 
expanding, and it would have colored itself $c_3$ if 
the leader were colored $c_1$. 
If the initial configuration is not in $\Pi$, at the end of Algorithm {\lea} at least one leader has an {\expd} neighbor, and the other leaders, if any, color themselves $c_2$ once they see a neighbor colored $c_2$.

\begin{figure}[ht]
    \centering
    \includegraphics[width=0.35\linewidth]{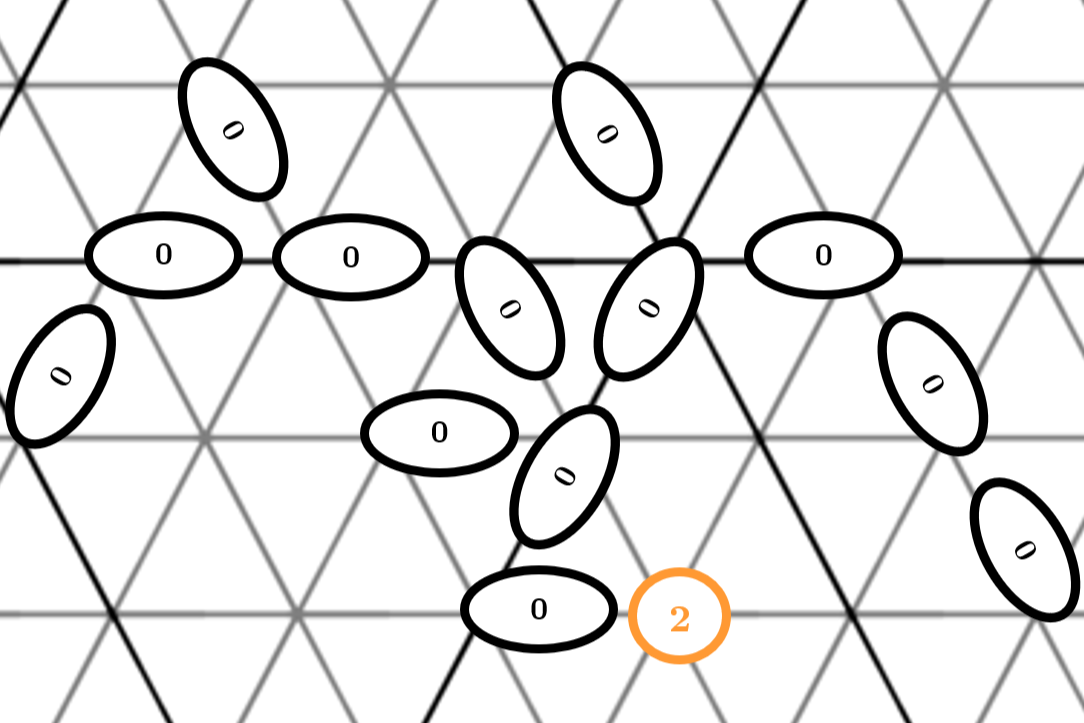} 
    \hspace{0.05\linewidth}
    \includegraphics[width=0.35\linewidth]{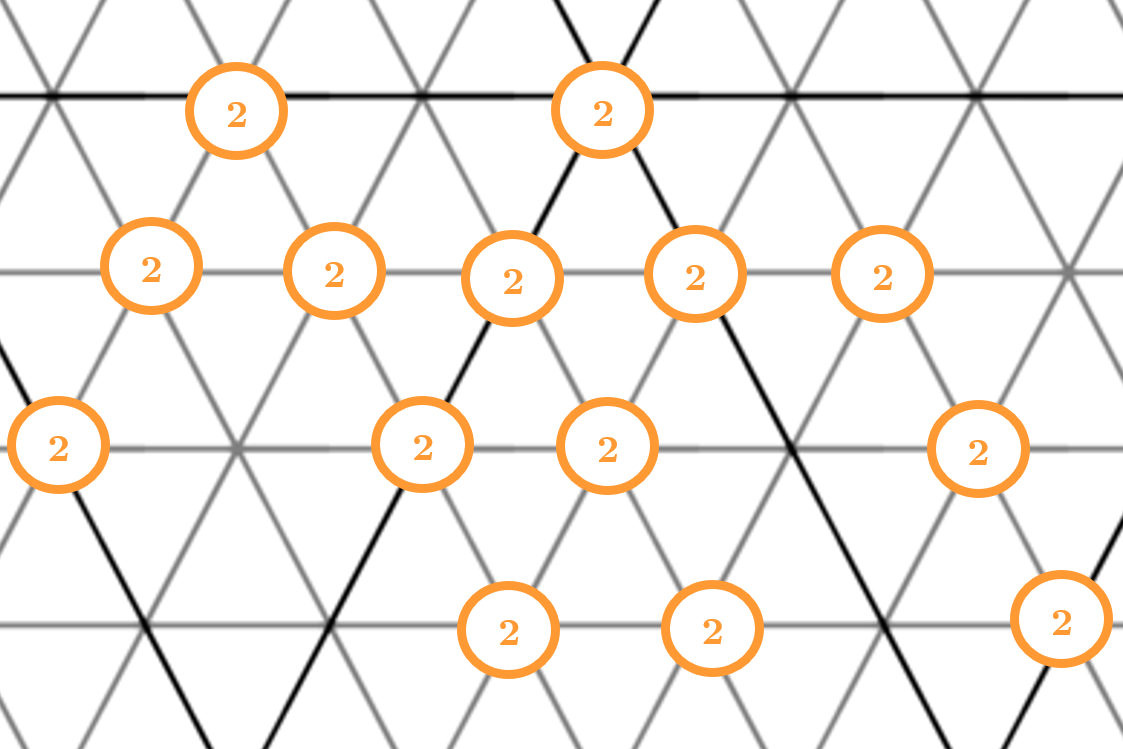}
    \caption{\emph{left}) starting from an initial configuration without particles colored $c_1$, a leader is elected and colors itself $c_2$; \emph{right}) the other particles gradually awaken and see at least a neighbor colored $c_2$, thus they color themselves $c_2$ as well and back-contract.}
    \label{fig:bin1}
\end{figure}

If instead the initial configuration is in $\Pi$, Algorithm {\lea} does not make any particle expand, since all the particles are already leaders; on the other hand, a leader cannot color itself $c_2$ without an {\expd} neighbor, since it could be colored $c_1$ without knowing it. In this case, each particle sees a small configuration, and a contracted particle that sees no {\expd} particle expands toward one of its neighbors, in order to provide such a neighbor. Then, any particle seeing an {\expd} neighbor colors itself $c_2$, back-contracting if {\expd}. Since all the particles are mutually adjacent, an {\expd} particle saw the colors of all the others before expanding, hence none of them is colored $c_1$. On the other hand, if a particle is colored $c_1$, all the other particles see it at each activation, hence they never expand, and the particle colored $c_1$ never has an {\expd} neighbor. Finally, whenever color $c_2$ appears, any {\expd} or {\cont} particle that 
gets activated, if it sees a neighbor colored $c_2$, 
colors itself $c_2$, back-contracts if it was {\expd}, 
and terminates when all its neighbors are colored $c_2$ 
and contracted (see Fig.~\ref{fig:bin1}).

In doing so, all the particles will 
terminate {\cont} (ready for a new input) and with the same color (i.e., taking the 
same decision and thus solving the consensus). 

\begin{theorem} \label{th:QTBCcorrect}
    For any $k \geq 2$, Algorithm {\qtbc} optimally solves the Binary Consensus problem in its Atomic Commitment version (see Section~\ref{sec:problems}) quiescently terminating in $\Theta(k)$ epochs for particles under {\silbot}, with the back-contraction, and {\fcom}, with just $4$ colors.
\end{theorem}

\begin{proof}
We first prove correctness and termination for initial configurations not in $\Pi$, separately for the two possible kinds of initial colors, i.e., with at least one particle colored $c_1$, and with all the particles colored $c_0$; then, we consider initial configurations in $\Pi$, and finally we prove the optimality of Algorithm {\qtbc} in terms of both epochs and colors.

Let the initial configuration be not in $\Pi$. Then no particle ever sees a small configuration: otherwise, by connectivity, the particles it sees would be all the particles, and since particles never change their positions, the initial configuration would be in $\Pi$. Hence, the second condition in Line \ref{qtbc:line7} and Line \ref{qtbc:line12new} are never verified.

\textbf{At least one particle initially colored $c_1$.} 
Let $p$ be such a particle, and notice that $N(p) \neq 
\emptyset$, since the initial configuration is connected 
and not in $\Pi$. We show that no particle ever colors 
itself $c_2$. By contradiction, let $p'$ be the first 
particle deciding to do so, at time $t'$: since no 
particle is colored $c_2$ before $t'$, $p'$ executes 
Line \ref{qtbc:line8} as a leader with an {\expd} neighbor, and Line \ref{qtbc:line2} 
is false for $p'$, i.e., $p'$ sees no particle colored 
$c_1$ or $c_3$.

Before $t'$, a particle colored $c_1$ can only change 
its color to $c_3$ (Line \ref{qtbc:line3}), and a particle colored 
$c_3$ keeps seeing the particle colored $c_1$ or $c_3$ 
that made it change color, since particles never change 
their positions (expansions are only toward occupied 
vertices): by induction, it keeps executing Lines \ref{qtbc:line2}-\ref{qtbc:line6}, 
it never changes its color, and after back-contracting 
it remains {\cont}. Hence, $p$ is always colored $c_1$ 
or $c_3$, and the particles in $N_2(p)$ execute Line \ref{qtbc:line2} 
at each activation, thus they never expand.

Let $E$ be the set of particles that never expanded 
before $t'$. A particle $q$ expands only by executing 
Algorithm {\lea} (Line \ref{qtbc:line12}), i.e., when it sees no particle 
colored $c_1$ or $c_3$; since an {\expd} particle 
becomes {\cont} again only by back-contracting when 
it colors itself $c_3$ (Line \ref{qtbc:line5}), all the {\cont} 
neighbors of $q$ belong to $E$, and since $G(N(q,C))$ is 
connected and not empty (Line \ref{algo:lea1} of Algo.~\ref{algo:leader}), $E$ remains 
connected after $q$ expands; this holds also when the expansions are executed after a delay, since the expansions of the particles not colored $c_3$ are the ones of Algorithm {\lea}, whose connectivity in the presence of pending expansions is guaranteed by Property P$2$ of~\cite{DDDNP20}. At $t'$, $p'$ and the 
{\cont} particles in $N_2(p')$ form a set $K$ of at 
most three mutually adjacent particles, none of them 
colored $c_3$, hence $K \subseteq E$. If $E \neq K$, by 
connectivity a particle of $E \setminus K$ is adjacent 
to a particle of $K$, i.e., it is a {\cont} particle 
in $N_2(p')$ outside $K$, a contradiction. Thus $E = K$, 
and $N(p) \subseteq K$. If $p' \neq p$, then $p$ is 
adjacent to a particle of $K$, hence $p \in N_2(p')$ 
and $p'$ sees it colored $c_1$ or $c_3$, a 
contradiction. If $p' = p$, all the neighbors of $p'$ 
belong to $N(p)$ and are {\cont}, contradicting 
that $p'$ has an {\expd} neighbor.

Therefore, no particle is ever colored $c_2$. By 
fairness and connectivity, color $c_3$ reaches at least 
one new particle per epoch (Line \ref{qtbc:line3}): within $O(k)$ 
epochs all the particles are colored $c_3$ and 
{\cont} (Line \ref{qtbc:line5}), and they quiescently terminate 
(Line \ref{qtbc:line6}), since a particle colored $c_3$ never changes 
its color nor its state.

\textbf{All the particles initially colored $c_0$.} No 
particle is ever colored $c_1$ or $c_3$, hence the 
particles execute Algorithm {\lea} until a leader colors 
itself $c_2$. By the same argument used above, when a 
particle is a leader, the {\cont} particles are 
exactly the leaders, i.e., Algorithm {\lea} has terminated, except possibly for expansions already computed and not yet executed, which can only reduce the set of {\cont} particles and do not affect the argument, 
which happens within $O(k)$ epochs~\cite{DDDNP20}. 
Since the initial configuration is not in $\Pi$, at 
least one particle is {\expd}, and by connectivity at 
least one leader has an {\expd} neighbor: once 
activated, it colors itself $c_2$ (Line \ref{qtbc:line8}). Color $c_2$ 
reaches at least one new particle per epoch, which back-contracts if {\expd} (Line \ref{qtbc:line10}): within $O(k)$ epochs 
all the particles are colored $c_2$ and {\cont}, and 
they quiescently terminate (Line \ref{qtbc:line11}), since Line \ref{qtbc:line7} keeps 
holding for a particle colored $c_2$, which hence never 
changes its color nor its state.

\textbf{Initial configuration in $\Pi$.} In this case, $k \in \{2,3\}$, all the particles are mutually adjacent, and each particle always sees a small configuration, i.e., all the other particles.

If at least one particle $p$ is initially colored $c_1$, all the other particles see $p$ colored $c_1$ or $c_3$ at each activation, hence they execute Lines \ref{qtbc:line2}-\ref{qtbc:line6}: they never expand, and they color themselves $c_3$. Thus, $p$ never has an {\expd} neighbor nor a neighbor colored $c_2$, hence no particle is ever colored $c_2$. Once $p$ sees a neighbor colored $c_3$, it colors itself $c_3$ and back-contracts if {\expd} (Lines \ref{qtbc:line3}-\ref{qtbc:line5}), and all the particles quiescently terminate colored $c_3$ (Line \ref{qtbc:line6}) within $O(1)$ epochs.

If instead all the particles are initially colored $c_0$, no particle is ever colored $c_1$ or $c_3$. Within one epoch, at least one particle expands toward a neighbor (Line \ref{qtbc:line12new}); notice that, even if more particles expand at the same time, each of them saw all the others colored $c_0$. Then, any particle seeing an {\expd} neighbor colors itself $c_2$ (Line \ref{qtbc:line8}), back-contracting if {\expd} (Line \ref{qtbc:line10}), and the remaining particles color themselves $c_2$ once they see a neighbor colored $c_2$: within $O(1)$ epochs all the particles are colored $c_2$ and contracted, and they quiescently terminate (Line \ref{qtbc:line11}).

\textbf{Optimality.} Consider $k$ aligned particles, 
where only one extreme particle is colored $c_1$. The 
adversary activates each particle exactly once per 
epoch, in decreasing order of distance from the particle 
colored $c_1$. Since a particle sees at distance at most 
two, and in one activation it can move by at most one 
vertex, the information on the presence of $c_1$ 
advances by a constant number of positions per epoch; 
hence, the particle at the other extreme cannot decide 
before $\Omega(k)$ epochs, since, according to the Atomic Commitment version of the problem we solve (see Section~\ref{sec:problems}), it must decide $c_1$, and it cannot do so before the information on the presence of the particle colored $c_1$ reaches it. Movements toward empty vertices, including autonomous contractions, do not change this bound: as observed in the proof of Claim~\ref{cla:imp2col}, they do not allow the particles to aggregate information, since the moving particles cannot acquire information they do not see. Finally, by Claim~\ref{cla:imp2col}, at least 
$4$ colors are necessary.
\end{proof}

\section{Majority Consensus} \label{sec:MC}

With respect to BC, MC requires a more complex strategy: 
the outcome depends on the difference of cardinality between particles colored $c_0$ and those colored $c_1$ in the initial configuration, i.e., more structured information is required. 
To accomplish this task, we consider the {\lumi} model, where the particles can see 
their own color and the color of the particles in their visibility 
range, with the addition of {\emph{chirality}}, and the back-contraction 
capability introduced 
and motivated in Section \ref{sec:LEandIMP}.

Recall that particles with chirality share a common handedness, i.e., common clockwise and counterclockwise directions. 

In what follows, 
we will use $p.ic$ to focus on the color represented by a particle $p$, i.e., $c_0$ or $c_1$; notice that, because of the operations described in Section \ref{sec:SMphase}, such a color may differ from $p$'s initial color, and it is $null$ if $p$ does not represent any of the two colors (see Section~\ref{sec:MCpseudocode} for details);
additionally, when we say that a particle takes a color $c_{0/1}$, i.e., using character `/' in the subscript between values, it means that the color can be chosen between only one of the values separated by `/'; in this example, the particle can take color $c_0$ or $c_1$.
Moreover, since each particle's color will represent different properties all together (e.g., the state, operation, initial color), we will use the following notation $c_{x,y,z,...}$; the subscript values represent the particle's properties to make them easier to understand for the reader.
Also recall that particles can only change color to implicitly express information. 

In what follows, we show that a constant number of colors (in our case $23$) is sufficient to encode all the information necessary to solve the MC problem.

Our Algorithm called Quiescently Terminating Majority Consensus ({\qtmc}) is composed of three main phases called \emph{Leader Election}, \emph{Subtree Majority}, 
and \emph{Propagation and Quiescent Termination}; a table describing all the colors used is reported in Table~\ref{tab:notation}, whereas the pseudocode of our algorithm is presented in Section~\ref{sec:MCpseudocode}.

\begin{table}[htbp]
\renewcommand{\arraystretch}{1.2}
\setlength{\tabcolsep}{2.5pt} 
\caption{Summary of the $23$ colors used to solve the majority consensus problem.}
\begin{tabular}{ll}
\toprule
\textbf{Color} & \textbf{Description} \\
\midrule
$c_{0/1}$ & particles' initial colors\\
$c_{l,0/1}$ &  leader with initial color $c_{0/1}$\\
$c_{l,e,0/1}$ & elected leader waiting for all the leaders to be colored, with initial color $c_{0/1}$ \\
$c_{l,p,0/1}$ &  leader executing the passing operation as father, with initial color $c_{0/1}$\\
$c_{p,0/1}$ &  non-leader executing the passing operation as father, with initial color $c_{0/1}$\\
$c_{l,C}$ &  leader executing the cancellation operation as father\\
$c_{C}$ &  non-leader executing the cancellation operation as father\\
$c_{C,c}$ &  child during the cancellation operation\\
$c_{l,null}$ &  leader with color $null$\\
$c_{null}$ &  non-leader with color $null$\\
$c_{S,c,0/1}$ &  child during the switch operation with initial color $c_{0/1}$\\
$c_{E,0/1}$ &  particle that has ended the operations with its child(ren), with initial color $c_{0/1}$\\
$c_{E,null}$ &  particle that has ended the operations with its child(ren) and has color $null$\\
$c_{T,{0/1}}$ &  decision that initially the majority color was $c_{0/1}$\\
$c_{T,null}$ &  decision that $c_0$ and $c_1$ were initially present with the same cardinality\\
\bottomrule
\end{tabular}
\label{tab:notation}
\end{table}

\subsection{Leader Election Phase} \label{sec:LEphase}

The first phase only involves the use of Algorithm {\lea}, 
thus we simply call it \emph{Leader Election}.

For each elected leader, Algorithm {\lea} creates a 
tree rooted at the leader: the configuration generated is composed of the leader(s) that is (are) the only {\cont} 
particle(s) in the configuration, and all the other particles are {\expd}. Also visually speaking, in the tree created, 
all the {\expd} particles are on vertices representing the children, and by expanding they establish the 
connection to their father. 
Moreover, notice that the maximum depth of the trees is at most the length of the longest simple path in the initial configuration, and in the worst case they coincide.

Thanks to this strategy, on the one hand we are sure that each child  has only one father 
since a particle can be {\expd} only toward a single vertex/particle, and on the other hand, because of the triangular 
grid each father particle has at most $6$ children (in which case it is the unique leader). 

\begin{figure}[ht]
    \centering
    \includegraphics[width=0.35\linewidth]{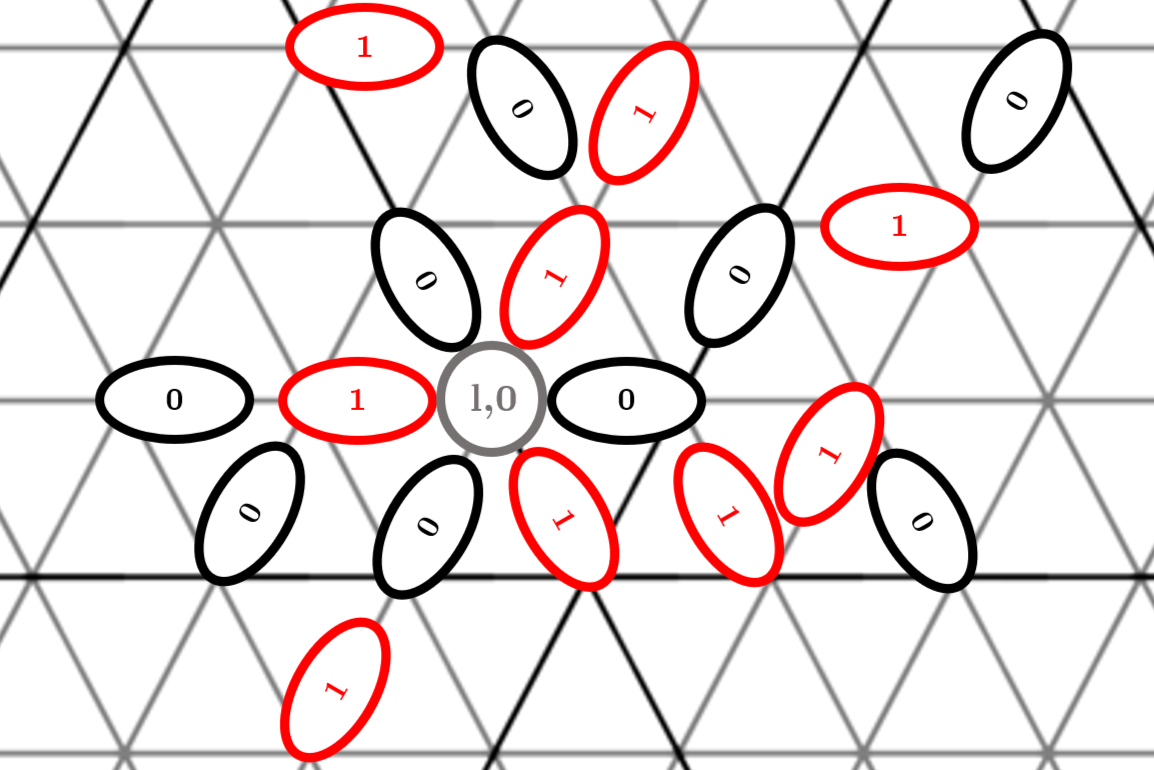} 
    \hspace{0.05\linewidth}
    \includegraphics[width=0.35\linewidth]{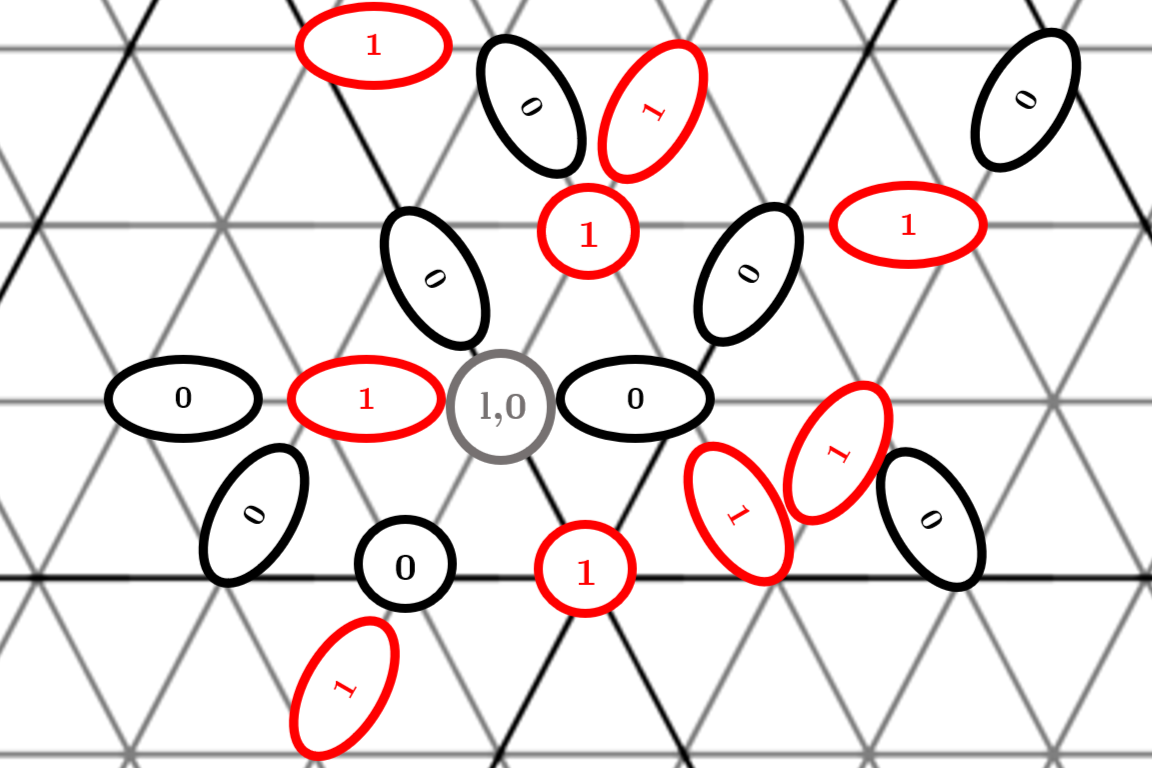}
    \caption{\emph{left}) from the configuration in Fig.~\ref{fig:init} \emph{left}, after coloring itself $c_{l,e,0}$, the leader colors itself $c_{l,0}$; \emph{right}) some children of the leader have been activated and they back-contracted.}
    \label{fig:phase1}
\end{figure}

After the leader(s) is (are) elected, it (they) 
first color itself (themselves) $c_{l,e,0/1}$, representing that it 
is (they are) an elected leader waiting for the other leaders, and 
its (their) initial color. A leader changes its color to $c_{l,0}$ 
(see Fig.~\ref{fig:phase1} \emph{left}) or $c_{l,1}$, depending on its 
initial color, only when it sees that it is the only leader and the 
only {\cont} particle in its visibility range, or that there are 
three leaders, all of them already colored. In this way, no child 
back-contracts before all the elected leaders have been colored: 
otherwise, an elected leader not yet activated could no longer 
recognize itself as a leader. 
Moreover, an elected leader colors itself $c_{l,e,0/1}$ only if no 
leader in its visibility range has a color different from 
$c_{l,e,0/1}$. Notice that an elected leader not yet colored is not 
a $leader$ in this sense, since it does not have a leader color: 
hence, the first elected leader that gets activated sees no leaders 
and colors itself, and the others see at most leaders colored 
$c_{l,e,0/1}$ and color themselves as well. On the contrary, a 
child that has back-contracted can never be mistaken for an elected 
leader: even if the contracted particles in its visibility range 
form a configuration in $\Pi$, it always sees its father with a 
leader color different from $c_{l,e,0/1}$, since it back-contracted 
only after its father left color $c_{l,e,0/1}$.

Recall 
that one, two, or three leaders can be elected with Algorithm {\lea}. Here, thanks to the use of colors, we can 
reduce these cases to only one or three leaders. 
In fact, when two leaders are elected, we allow the leaders to 
decide to expand toward each other. 
This happens only when exactly two leaders are elected and both of them are colored $c_{l,e,0/1}$.
Because of {\silbot}, only one of them will be able to expand, leaving 
only one leader in the configuration.
The leader whose expansion is prevented does not change its color, thus it remains colored $c_{l,e,0/1}$; being now the only {\cont} particle in its visibility range, at its next activation it changes its color to $c_{l,0/1}$.

The configurations composed of at most three mutually adjacent particles (i.e., $k \leq 3$ and all the particles are leaders without children) are handled separately: since under {\lumi} each particle sees its own color and the colors of all the other particles, it directly computes the majority color $c_j$ ($j=null$ in case of tie) and takes the termination color $c_{T,j}$ (Line \ref{qtmcthree} of QTMC); a particle that sees a neighbor colored $c_{T,j}$ takes the same color, and a particle terminates when all the particles are colored $c_{T,j}$. Since the configuration is connected and particles never move to empty vertices, a particle recognizes this case if and only if the whole configuration is composed of at most three mutually adjacent particles. In particular, for $k=1$ the only particle takes the termination color representing its own color and then terminates, and for $k=2$ the two leaders do not need to expand toward each other.

Moreover, thanks to these colors, the particles are able to understand that the leader election has been completed and, whenever a 
particle {\expd} toward a leader gets activated, 
it back-contracts (see Fig.~\ref{fig:phase1} \emph{right}) if its father is a leader not colored $c_{l,e,0/1}$.

If there is only one leader elected, then all its {\cont} neighbors are its children; 
if there are three leaders elected, 
each leader $p$ has as children the {\cont} particles that are neighboring only $p$ itself as leader, 
plus the particles neighboring two leaders (because of the triangular grid) which are computed as follows. The two leaders $p$ and $p'$ that are 
sharing such particle as neighbor do the following: $p$ and $p'$ consider the direction of the edge connecting themselves to 
the other leader; then they compute the clockwise angle starting from the other leader, until reaching the shared neighbor; 
the one of the two which computes the smallest angle, is the father of that particle. Because of the two-hops visibility, they can both compute their own angle and the angle of the other leader.

Once the leader(s) is (are) elected, and at least one of its children gets activated and back-contracts, the second phase called \emph{Subtree Majority} begins.

\subsection{Subtree Majority Phase} \label{sec:SMphase}

First of all we specify the \emph{father-child} connection introduced in the previous phase: a particle $p$ {\expd} toward a particle $p'$, establishes a relationship such that $p$ is the \emph{child} of $p'$, and $p'$ is the \emph{father} of $p$. Regarding the leader(s) particle(s), in this phase its (their) children are the {\cont} particles neighboring the leader(s) itself (themselves) as previously specified. Then, the relationship is furthermore established by making the leader expand toward one of its children: this is the only case where the father (i.e., the leader) is {\expd} toward its child.

The leader is the first particle executing one of the three basic operations of our strategy, called \emph{passing}, \emph{cancellation}, and \emph{switch}. Those operations will be first explained for the leader executing them, and then we will specify what happens when they are executed by  non-leader particles.
At the beginning of this phase, the activated leader decides to expand toward one of its children, selected arbitrarily, which is {\cont} and with color $c_{0/1}$.

\begin{figure}[ht]
    \centering
    \includegraphics[width=0.17\linewidth]{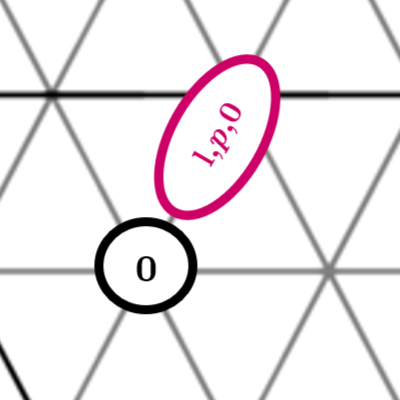} 
    \caption{Focus on a leader executing the passing, expanding and changing color to $c_{l,p,0}$.
    }
    \label{fig:pass}
\end{figure}

\blocco{Passing}Whenever the leader $p$ expands (or is already {\expd}) toward a particle $q$ that has its same initial color represented, the operation selected is the \emph{passing}. While expanding, the leader 
changes color to $c_{l,p,0/1}$ to express that it is simply passing 
the operation to $q$, and to represent its own initial color $c_0$ or $c_1$ (see Fig.~\ref{fig:pass}). Once activated $q$ sees the leader which is its father, colored $c_{l,p,0/1}$, checks its own initial color and does one of the following:

\begin{itemize}
    \item if $p$ and $q$ actually share the same initial color, then the passing operation is truly meant for $q$;  $q$ ``receives'' the passing and moves on with the next operations with its child;

    \item if $p$ and $q$ have different initial colors represented (i.e., one $c_0$ and the other $c_1$), possibly depending on the asynchrony or other operations that occurred, then $q$ does not do anything and waits for $p$ to be activated again and change color to execute the proper operation.
\end{itemize}

\begin{figure}[ht]
    \centering
    \includegraphics[width=0.17\linewidth]{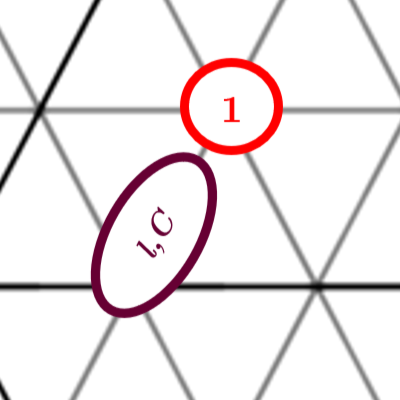} 
    \hspace{0.025\linewidth}
    \includegraphics[width=0.17\linewidth]{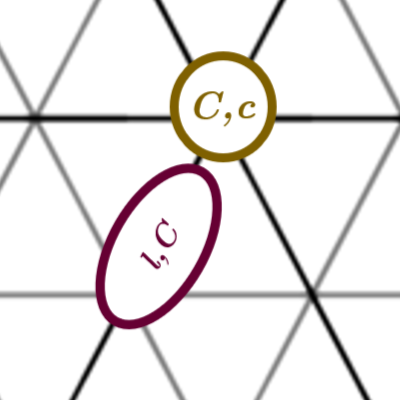}
    \hspace{0.025\linewidth}
    \includegraphics[width=0.17\linewidth]{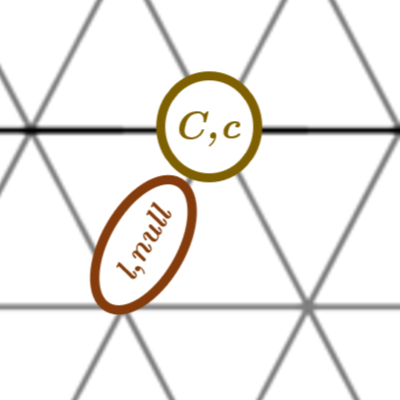} 
    \hspace{0.025\linewidth}
    \includegraphics[width=0.17\linewidth]{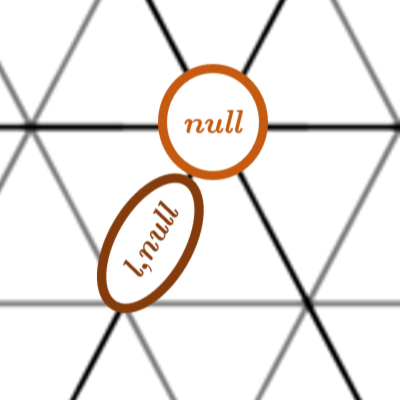}
    \caption{A focus on the four steps of the cancellation operation with a leader as father.
    }
    \label{fig:canc}
\end{figure}

\blocco{Cancellation}In case the leader $p$ colored $c_{l,0/1}$ expands (or is already {\expd}), toward a particle $q$ with opposite initial color represented (i.e., $q.c=c_0$ if $p.c=c_{l,1}$, $q.c=c_1$ if $p.c=c_{l,0}$), the selected operation is the \emph{cancellation}. The goal of this operation is to have both $p$ and $q$ representing a color, called $null$, which means that it is ``null'' toward the global majority count. To do so, $p$ operates as follows (see Fig.~\ref{fig:canc}):

\begin{itemize}
    \item $p$ expands (or is already {\expd}) toward $q$ and changes color to represent that it is the leader initializing the cancellation operation; this color is $c_{l,C}$; 

    \item $q$ once activated sees $p$ with color $c_{l,C}$ 
    and changes its color to $c_{C,c}$ to manifest that it is ready for the cancellation. Here the subscript $c$ represents the child status;

    \item $p$ colored $c_{l,C}$ 
    sees $q$ colored $c_{C,c}$, and changes its color to $c_{l,null}$;

    \item $q$ with color $c_{C,c}$, sees its father $p$ with color $c_{l,null}$ and changes its color to $c_{null}$.
\end{itemize}

If a non-leader particle initiates the cancellation then it takes color $c_{C}$, whereas at the end of the operation it takes color $c_{null}$ as well.

\begin{figure}[ht]
    \centering
    \includegraphics[width=0.17\linewidth]{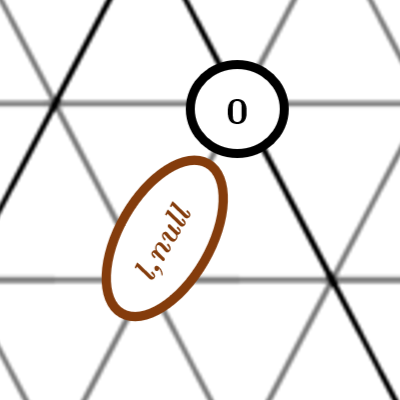} 
    \hspace{0.025\linewidth}
    \includegraphics[width=0.17\linewidth]{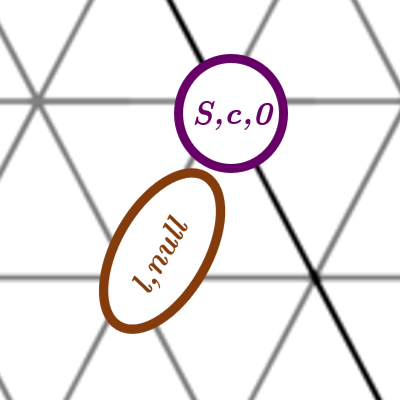}
    \hspace{0.025\linewidth}
    \includegraphics[width=0.17\linewidth]{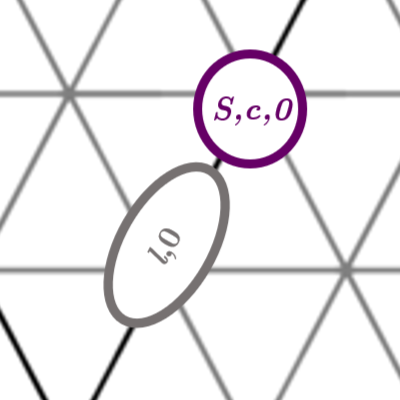} 
    \hspace{0.025\linewidth}
    \includegraphics[width=0.17\linewidth]{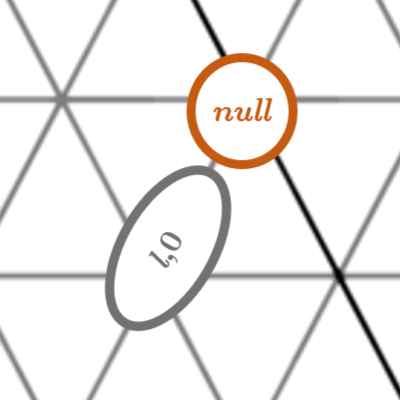}
    \caption{A focus on the four steps of the switch operation with a leader as father.
    }
    \label{fig:switch}
\end{figure}

\blocco{Switch}In case the leader $p$ is colored $c_{l,null}$, it decides to expand (or is already {\expd}) toward a particle representing initial color $c_{0/1}$, to execute the \emph{switch} operation. 
Notice that, since a $null$ leader does not represent any color, while expanding it does not change its color, differently from the passing and the cancellation.
With this operation, we want to make the $null$ colors shift toward the border of the configuration (leaves of the tree) and make the colors still representing $c_{0/1}$ as initial color, move toward the leader (root of the tree).
In order to do so, the leader proceeds as follows (see Fig.~\ref{fig:switch}):

\begin{itemize}
    \item $p$ expands toward $q$ (or is already {\expd}) maintaining its color $c_{l,null}$, to manifest that it is the leader ready for the switch $S$ operation, and that its color is $null$;

    \item $q$ sees its father $p$ colored $c_{l,null}$ and changes its color to $c_{S,c,0/1}$, which is a color representing that it is a child in-between the switch operation with its father, and that its initial color is $c_{0/1}$;

    \item $p$ sees $q$ colored $c_{S,c,0/1}$ and takes the initial color represented by $q$, i.e., it changes its own color to $c_{l,0/1}$;

    \item $q$ sees itself colored $c_{S,c,0/1}$ and its father $c_{l,0/1}$, thus it colors itself $c_{null}$.
\end{itemize}

\blocco{Operations by non-leader particles}For non-leader particles, the passing, cancellation, and switch operations work in the same way but some colors taken by the father differ. 
Moreover, the non-leader father does not expand since the leader is the only father that is {\expd} toward its child; all the other father-child relationships are established in the Leader Election phase.
The differences in the colors are the following:

\begin{itemize}
    \item for the passing operation, the father takes color $c_{p,0/1}$, instead of $c_{l,p,0/1}$;

    \item for the cancellation operation, in the first step the father takes color $c_C$ instead of $c_{l,C}$.
    As its last action in the operation, the father takes color $c_{null}$ instead of $c_{l,null}$;

    \item for the switch operation, in the first step the father maintains color $c_{null}$ instead of $c_{l,null}$.
    Then, when the father changes color at its last step in the operation, it takes color $c_{0/1}$ instead of $c_{l,0/1}$.
\end{itemize}

Each child $q$ interprets those different colors in the same proper way, because it understands if its father is a leader or not, and thanks to that it expects to react to a specific set of colors. In other words, if its father is not a leader, $q$ knows that for the passing operation, for example, its father will take color $c_{p,0/1}$ and not $c_{l,p,0/1}$.

Another difference when the father is not a leader is that such a father particle can have more than one child to operate with, 
whereas the leader to begin the operations expands toward a child, and in so doing is ``physically'' establishing one specific 
connection.
Therefore, if a non-leader father has more than one child, 
to select the order of the children to check for the operations, 
it exploits the chirality 
as follows: starting from the direction of its own expansion or, if child of the leader, 
the direction of the edge connecting itself to that leader, the 
children are selected in clockwise order; since the particles have two-hops visibility, 
both father and children are able to agree on such order. 

\blocco{Ending Colors}Whenever a particle $q$ with color $c_{null}$ or with color $c_{0/1}$ but with its father colored $c_{p,0/1}$ or $c_{l,p,0/1}$ (if leader)
with whom it shares the initial color represented, sees that it has no children (i.e., $q$ is a leaf), 
it changes its color to 
one representing its own initial color $c_{0/1}$, or that its color is now $null$, and that for the time being its job has ended;
these ``ending'' colors are $c_{E,0/1}$, or $c_{E,null}$ if the particle's color had changed to $null$.

Any particle $p$ (not leaf of the tree) with only one child, if when activated sees its child with an ending color, and if it also sees that it does not need to operate further with its father, then it changes its color to an ending one as well, so that this sequence of ``ending-coloration'' can ``move up'' from the leaves, toward the root (leader) of the subtree.

In the case where $p$ has more than one child, any child and $p$ itself know that the operations on the subtree of a child $q$ end only when $q$ is representing an ending color. Only then, the operations can involve the subsequent child in the chirality order, and $p$ changes its color to execute the appropriate operation once activated. In other words, a father operates in the chirality order with a child (and its subtree) until that child takes an ending color, and both father and children understand which is the child involved in the current operations at any time. Nonetheless, any activated particle always checks both its father's color and its child's color, before taking any decision. This is needed because we want to prevent the same particle from being involved in two cancellations at the same time.
In fact, the operations in this phase are synchronized as follows:

\begin{itemize}
    \item the leader is the first one executing any operation on a subtree and freely decides what to do only considering its own color and the color of the child where it is {\expd} toward;

    \item a non-leader particle $q$ with color $c_{0/1}$ can always start a switch operation with its father colored $c_{null}$ or $c_{l,null}$, regardless of its children's color. In fact, the switch is the operation with highest priority;

    \item a non-leader particle $p$ can start a cancellation or passing operation with one of its children only if its father has an appropriate passing color (i.e., passing with same initial color represented); 

    \item a non-leader particle $p$ that executed a switch operation with its child $q$, before changing color to execute another operation with its father, waits for $q$ to acquire color $c_{null}$ and complete the switch operation.
\end{itemize}

After all the children of $p$ have taken an ending color, $p$ itself checks again its children in the chirality order, to see if there are other possible operations to execute; this is needed because from one of the subtrees operations $p$ itself could have changed color. The passing operation will not be an option in this case since a subtree only composed of particles with ending colors, does not need to be checked again in depth with the passing: if there were switch or cancellation operations to be executed, then they would have already been completed. 
After those additional checks with its children and with its father, $p$ changes its color to an ending one depending on the color it currently represents, i.e., $p$'s color becomes $c_{E,0/1/null}$. 

Once a leader sees that the child where it is {\expd} toward has one of the ending colors, it back-contracts maintaining its present color $c_{l,0/1/null}$; the only exception is a leader colored $c_{l,null}$ {\expd} toward a child colored $c_{E,0/1}$, which instead waits for the child to start a switch operation. Moreover, a leader does not start a new operation with a child colored $c_{S,c,0/1}$, i.e., it waits for the child to complete the switch operation, exactly as a non-leader father does. Then it checks its own color and expands toward one of its {\cont} children without an ending color, also changing color to execute the appropriate operation. Exactly as a non-leader father with more than one child, the leader itself repeats those operations until all its children have an ending color.

At this point, from its own color, the leader $p$ again checks all its children to see if there are other cancellation or switch operations to execute. Notice that when the leader checks its children, it does not exploit the chirality. This is given by two main factors: $i)$ it is not needed to make it clear with which child $p$ is operating, since it is clearly visible from its expansion direction; $ii)$ its children could be symmetrically positioned or disconnected from each other, thus chirality would not be helpful.

\begin{figure}[ht]
    \centering
    \includegraphics[width=0.35\linewidth]{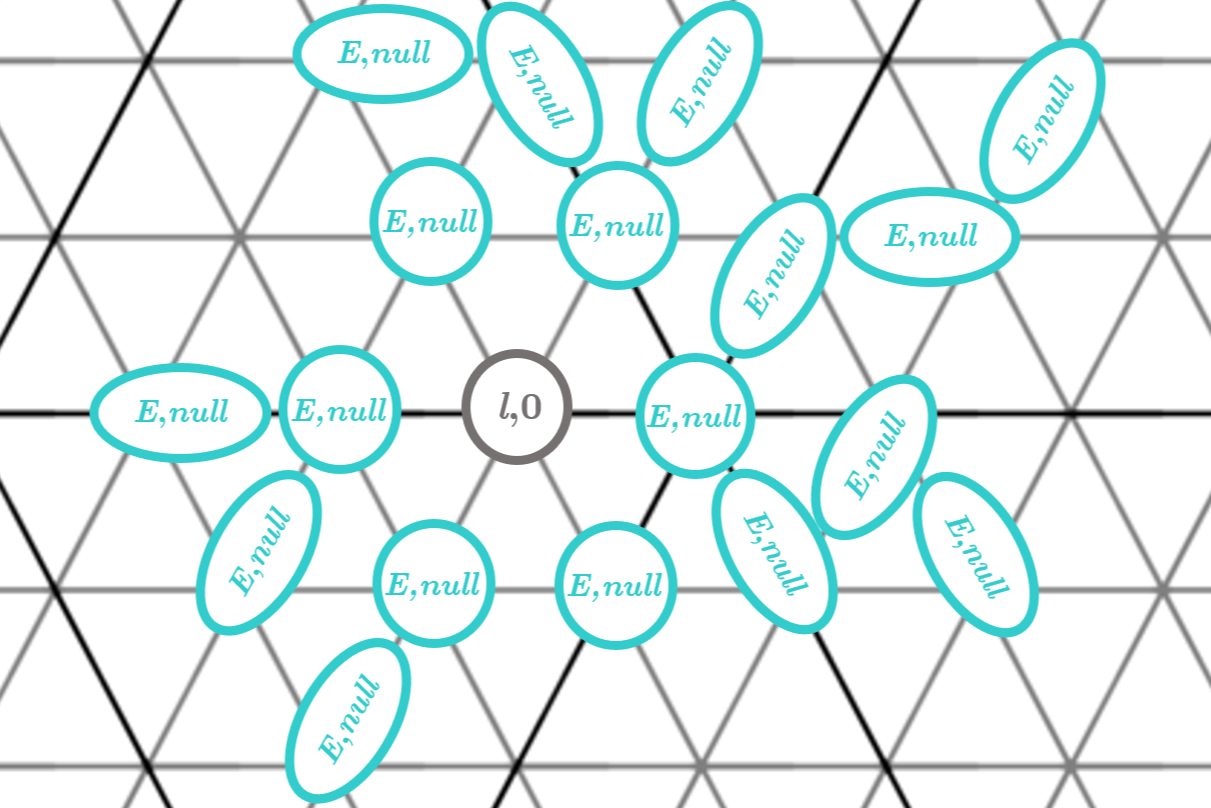} 
    \caption{Configuration at the end of the Subtree Majority phase, starting from Fig.~\ref{fig:init} \emph{left}.
    The Subtree Majority phase, continuing with the execution from Fig.~\ref{fig:switch}, ended with all the particles colored $c_{E,null}$ except the leader, colored $c_{l,0}$. In fact, in the initial configuration from Fig.~\ref{fig:init} \emph{left}, there were $10$ particles colored $c_0$ and $9$ colored $c_1$.
    }
    \label{fig:subfinal}
\end{figure}

If there is only one leader elected, the Subtree Majority phase ends when the leader has all its children with an ending color and no more 
operations are available (see 
Fig.~\ref{fig:subfinal}). Then, the last phase, called \emph{Propagation and Quiescent Termination}, begins.

If instead there are three leaders, they could also operate a cancellation operation between each other.
In fact, when the three leaders have all their respective children with an ending color, they look at each 
other's color, and they could notice that other operations are available to execute between them (if not, also in 
this case the \emph{Propagation and Quiescent Termination} begins). Such operations and decisions between leaders take place only when none of the three leaders is colored $c_{l,e,0/1}$, i.e., after all of them have completed the Leader Election phase; moreover, a leader colored $c_{l,e,0/1}$ that sees a termination color copies it (the termination block of QTMC precedes the lines of the Leader Election phase). The leaders are able to understand that all 
three of them can now operate with each other because they all can see their respective children, if any. Notice 
that with three leaders, a leader could have no children at all; therefore such particle after the election skips 
the Subtree Majority phase because it is not needed at all.

If a leader is colored $c_{l,null}$, at this point of the phase it does nothing because in the subtrees of its children all the particles are colored $c_{E,null}$. Instead a leader $p$ colored $c_{l,0/1}$ must operate a cancellation operation with another leader $p'$ with its opposite initial color represented. The possible cases are the following:

\begin{itemize}

    \item if between the three leaders two (say $p$ and $p'$) have the same initial color $c_{0/1}$ represented, then the other leader $p''$ is the only one with the other initial color represented. In this scenario only $p''$ once activated decides to expand, and it does so toward its leader neighbor closer in the clockwise direction. While expanding, it also initiates the cancellation operation changing color to $c_{l,C}$;
    
    \item  if one of the three leaders is colored $c_{l,null}$, then one, say $p$, is colored $c_{l,0}$ and the other $p'$ is colored $c_{l,1}$ (otherwise no operations would be available). In this case, $p$ and $p'$ both decide to expand toward each other and initiate the cancellation operation. Because of the {\silbot} model, only one actually manages to expand and change color, while the other remains {\cont}.
\end{itemize}

This is the first time that two leaders execute operations between each other. In fact, in the colors of the operations we need to specify some small changes in order to make those particles maintain their leader status visible.

During the cancellation operation, the father particle $p$ maintains its leader status as already explained during the operation description, whereas the child $p'$ (leader as well) first changes color to $c_{C,c}$, which is not a leader color. Nonetheless, at any step of the operation $p'$ sees exactly two leaders: $p$, which is {\expd} toward it, and $p''$. Since a child involved in a cancellation with its leader father always sees either one or three leaders, $p'$ understands to be a leader as well, and therefore at the last step of the operation it changes color to $c_{l,null}$, instead of $c_{null}$, completing the cancellation.

After this step, before doing anything else $p'$ waits for $p$ to be activated again 
and to back-contract. Then at their next activation, both $p$ and $p'$ check their respective children to see if there is someone with 
which to start a new switch operation.

Once both $p$ and $p'$ have ended again the operations with their children, the three leaders check their colors again as described before to see if other operations are needed; when those are not available anymore, the leaders understand the majority color and they proceed with the last step of the phase (and of the strategy).

\subsection{Propagation and Quiescent Termination Phase} \label{sec:TQTphase}

\begin{figure}[ht]
    \centering
    \includegraphics[width=0.35\linewidth]{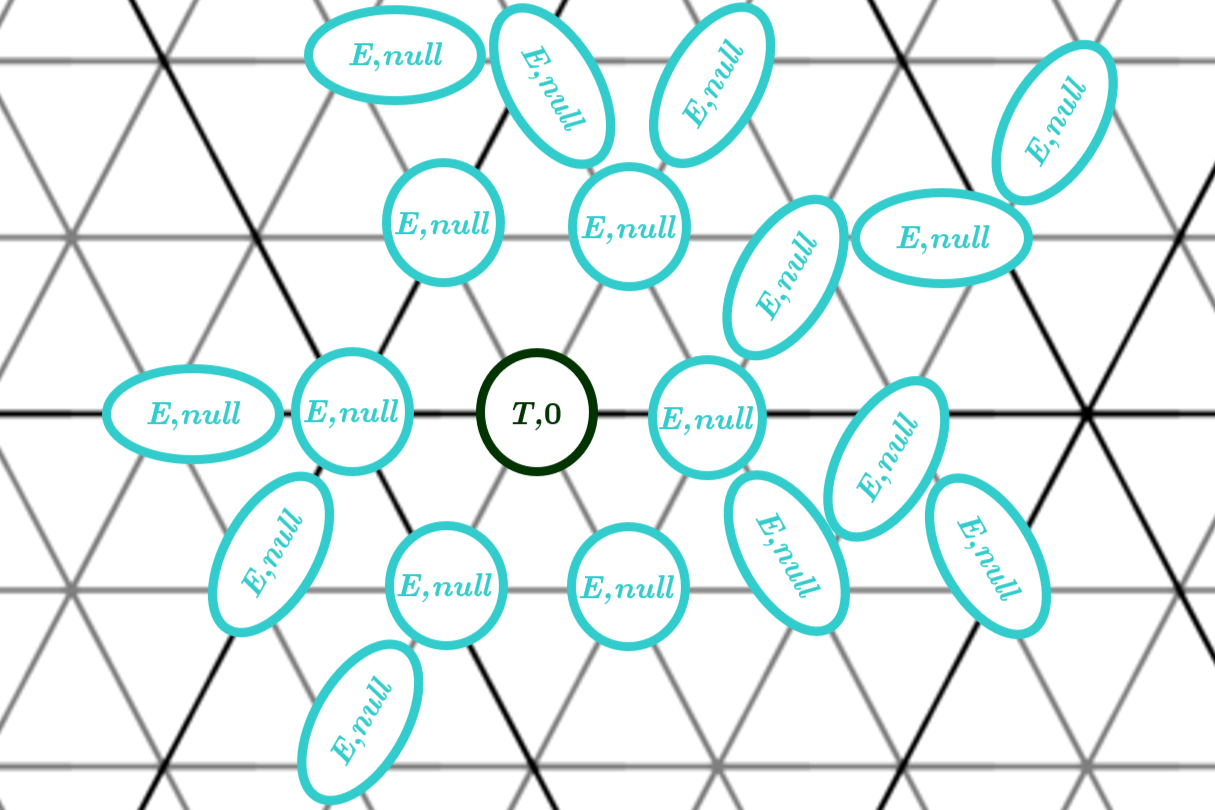} 
    \hspace{0.05\linewidth}
    \includegraphics[width=0.35\linewidth]{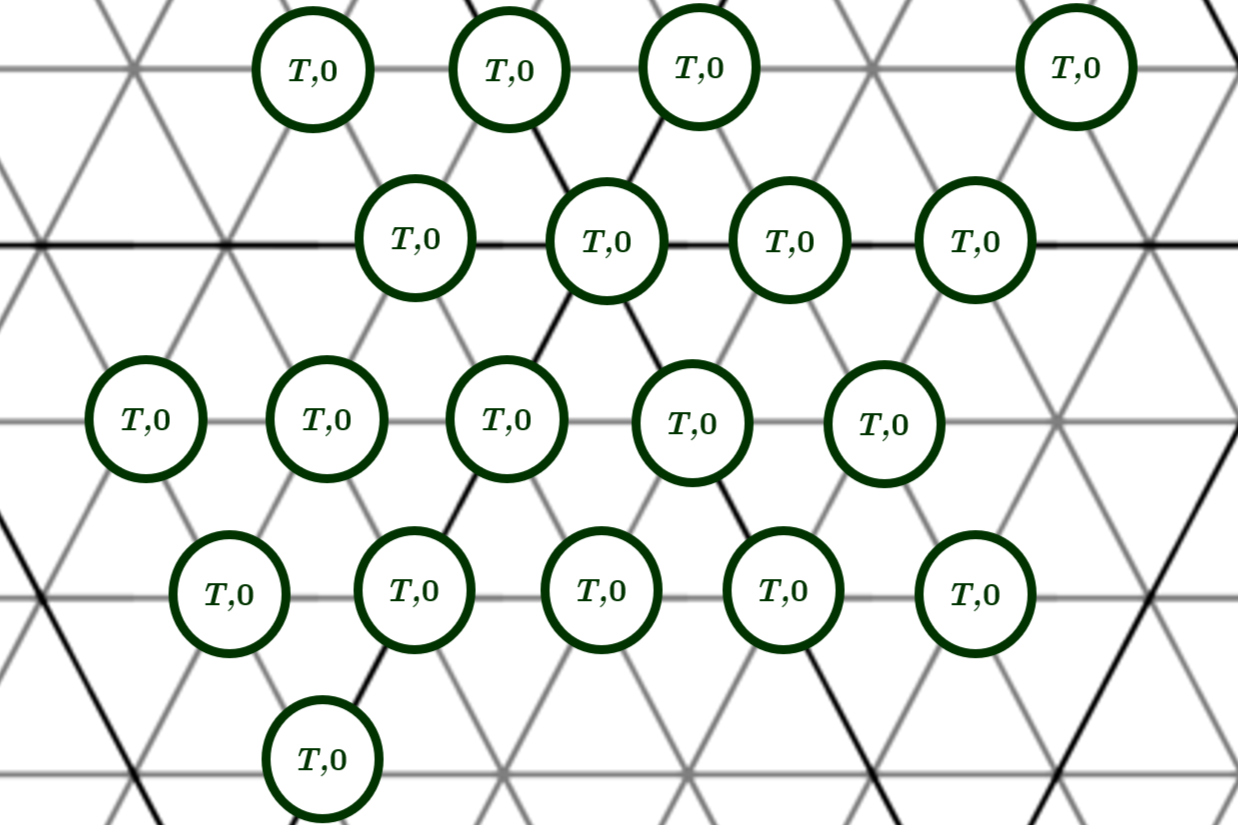}
    \caption{\emph{left}) from the configuration in Fig.~\ref{fig:subfinal}, the leader understands the majority color and colors itself $c_{T,0}$; \emph{right}) the final configuration with all the particles {\cont} and colored $c_{T,0}$.}
    \label{fig:final}
\end{figure}

In this final phase, if there is only one single initial color (or $null$) represented by the leader(s) and its (their) children, then that color is the one that was in majority in the initial configuration (or if $null$ the two colors were initially present with the same cardinality). In these cases, 
the leader(s) can directly proceed to propagate the final result deciding the proper color and quiescently terminate. Those terminating colors are $c_{T,0}$ or $c_{T,1}$ if the majority color in the initial configuration was $c_0$ or $c_1$, respectively (see Fig.~\ref{fig:final} \emph{left}). If instead the colors were present in the initial configuration with
the same cardinality, i.e., now all the particles represent a $null$ color, the leader(s) takes color $c_{T,null}$.

Then, any activated particle seeing such termination color in its neighborhood, back-contracts if it was {\expd} and takes the same color. In so doing, the termination color propagates to all the particles which will quiescently terminate because all their neighbors will be {\cont} and with the same color, eventually, all deciding the same color (see Fig.~\ref{fig:final} \emph{right}).

\subsection{Pseudocode} \label{sec:MCpseudocode}

In this section, we report the pseudocode of Algorithm {\qtmc} (Algo.~\ref{algo:qtmc}) and of its sub-procedures nlQTMC (Algo.~\ref{algo:nlmc}) and lQTMC (Algo.~\ref{algo:lmc}), executed by non-leader and leader particles, respectively. The colors used are those summarized in Table~\ref{tab:notation}.

Let a \emph{leader} particle be a particle representing its leader status with its color, i.e., with a color such as $c_{l,0/1}$ and all the other leader colors presented in Table \ref{tab:notation}. Given a particle $p$, $p.ic$ denotes the color $c_0$ or $c_1$ represented by $p$, i.e., the one indicated by the subscript $0$ or $1$ of its color; if $p$'s color has no such subscript (i.e., it is a $null$ color, or one of the colors $c_C$, $c_{l,C}$, and $c_{C,c}$ used during a cancellation), then $p.ic$ is $null$. Whenever $p.ic$ or $q.ic$ is $null$, both conditions $p.ic = q.ic$ and $p.ic \neq q.ic$ are considered false. When a particle $q$ defined by a \emph{Let} statement does not exist, the conditions involving $q$ are considered false, and the other conditions are evaluated as usual. The children of a non-leader particle $p$ are the particles {\expd} toward $p$; in particular, a leader {\expd} toward its child $p$ is not a child of $p$.

Moreover, a {\cont} particle colored $c_{C,c}$ that 
sees exactly two leaders in its visibility range, one of which is 
{\expd} toward it, is also considered a leader. This happens only 
to a leader acting as child in a cancellation with another leader 
(see Section \ref{sec:SMphase}): in fact, a child involved in a cancellation with 
its leader father sees either one leader (if only one leader has 
been elected) or three leaders (if three leaders have been elected, 
since they are mutually adjacent).

\begin{algorithm}[htbp]
\caption{Quiescently Terminating Majority Consensus (QTMC)} \label{algo:qtmc}
\begin{algorithmic}[1]
{\footnotesize
\Require{A particle $p$.}
\Ensure{Action to be taken by particle $p$.}\\
    Let $p.c$ be $p$'s color;\\
    Let $p.ic$ be the color $c_0$ or $c_1$ represented by $p$, or $null$ if $p$'s color does not represent any of \halftab them; \\
    Let $j=0,1,null$;
    \If{$p$ and the particles in $N_2(p)$ are at most three, {\cont}, and mutually adjacent} \label{qtmcthree}
        \If{$p.c=c_{T,j}$}
            \If{$\forall y \in N(p)$, $y.c=c_{T,j}$} $p$ realizes termination;
            \EndIf
        \ElsIf{$\exists\, y \in N(p) : y.c=c_{T,j}$} $p.c \gets c_{T,j}$;
        \Else{ $p.c \gets c_{T,j}$, where $c_j$ is the majority color among $p.c$ and the colors of its neighbors ($null$ in case of tie);}
        \EndIf
    \ElsIf{$p.c = c_{T,j}$ $or$ $\exists\, x \in N(p) : x.c = c_{T,j}$}  \label{qtmcnew8} 
        \If{$\forall y \in N(p)$, 
            $p.c=y.c=c_{T,j}$}
                $p$ realizes termination; \label{qtmc7}
        \Else{
        \If{$p$ is {\expd}} 
            $p$ back-contracts; \label{qtmc5} 
        \EndIf \\
        \hspace*{3em} $p.c \gets c_{T,j}$; \label{qtmc6}
        }
        
        \EndIf
    \ElsIf{$p$ is an elected leader $and$ $p.c=c_{0/1}$  $and$ $no$ $leader$ $in$ $N_2(p)$ has a color different from $c_{l,e,0/1}$   }
            $p.c \gets c_{l,e,p.ic}$;  \label{qtmclead}
    \ElsIf{
        $\{z \in N_2(p) \setminus \{p\} : z$ $is$ {\cont}$\} = \{p'\}$ $and$ $p.c, p'.c = c_{l,e,0/1}$} 
        $p.c \gets c_{p.ic}$ $and$ $p$ expands along $(p,p')$;
        \label{qtmconelead}
    \ElsIf{$p.c = c_{l,e,p.ic}$} \label{qtmcnew6}
        \If{($|\{z \in N_2(p) \cup \{p\} : z$ $is$ $leader\}| = 3$) $or$ ($p$ $is$ the only $leader$ $and$ all the 
         {\cont} \tab \tab particles in $N_2(p)$ are $leaders$)}
        $p.c \gets c_{l,p.ic}$; \label{qtmcnew7}
        \EndIf
 
	\ElsIf{$p$ is not a $leader$ $and$ $p.c \neq c_{T,j}$} \label{algo:qtmc5}
        $p$ executes Algorithm nlQTMC;
    \ElsIf{$p$ is a $leader$ $and$ $p.c \neq c_{T,j}$} \label{algo:qtmc6}
        $p$ executes Algorithm lQTMC;
    \EndIf
}

\end{algorithmic}
\end{algorithm}

\begin{algorithm}[htbp]
\caption{Non-Leader QTMC (nlQTMC)} \label{algo:nlmc}
\begin{algorithmic}[1]
{\footnotesize
\Require{A non-$leader$ particle $p$.}
\Ensure{Action to be taken by particle $p$.}
        \If{$p.c = c_{0/1}$ $and$ ($p$ is {\cont}) $and$ ($!\exists$ $x \in N(p):x$ is $leader$)} \label{algo:nlmc4}
            \newline \hspace*{0.5em} $p$ executes Algo.~\ref{algo:leader};
        \ElsIf{$p$ is {\expd} along $(p,x)$ with $x$ $leader$ $or$ ($x$ {\cont}, $x.c=c_{0/1}$, $and$ no $leader$ in $N(x)$ has a color different from $c_{l,e,0/1}$)} \label{algo:nlmc5}
            \If{$x$ $is$ $leader$ $and$ $x.c \neq c_{l,e,0/1}$}
                $p$ back-contracts; \label{algo:nlmc5.2}
            \EndIf
        \ElsIf{$p.c \neq c_{E,null}$ $and$ [($p$ is {\cont} $and$ $\exists$ $x\in N(p):x$ is $leader$ $and$ {\expd} along \newline \hspace*{0.5em}  $(x,p)$) $or$ 
        ($p$ is {\expd} along $(p,y)$ with $y$ non-$leader$)]} \label{algo:nlmc6} \\
            \hspace*{1.1em} Let $p$ be the child toward which $x$ is {\expd}, or the first child of $y$ in the chirality order 
            \newline \hspace*{1.1em} such that ($p.c \neq c_{E,j}$) $or$ ($\forall w: w$ is a child of $y$, $w.c=c_{E,j}$ $and$ [($y.c \neq c_C$ $and$ \newline \hspace*{1.1em} $p.c \neq c_{E,null}$) $or$ ($y.c = c_C$ $and$ $p.ic \neq z.ic$, with $z$ the father of $y$)]); 
            \label{algo:nlmc7}
            \If{$p$ has no children $and$ $[(x.c/y.c = c_{l,p,0/1},c_{p,0/1}$ with $p.ic=x.ic/y.ic)$ $or$ 
            \newline \hspace*{2em}($p.c=c_{null}$)]}
                \If{$p.c = c_j$}
                    $p.c \gets c_{E,j}$; \label{algo:nlmc9}
                \EndIf 
            \Else{
            \If{($\forall z \in N(p):z$ is a child of $p$, $z.c=c_{E,j}$) $and$ ($p.c \neq c_{C},c_{S,c,p.ic},c_{C,c}$)} 
                \If{$\exists$ $q\in N(p):q$ is {\expd} along $(q,p)$ $and$ $q$ is the first child of $p$ in the 
                \newline \hspace*{4.75em}
                chirality order such that $\big[(p.ic \neq q.ic$ $and$ $x.c/y.c=c_{l,p,p.ic},c_{p,p.ic})$ $or$
                \newline \hspace*{4.75em} $(p.c=c_{null}$ $and$ $q.c=c_{E,0/1})\big]$} \label{algo:nlmc12}
                    \If{$p.ic \neq q.ic$} $p.c \gets c_{C}$ \label{algo:nlmc13}
                    \Else{ $nil$;}
                    \EndIf
                \Else{
                        \If{$x.c/y.c=c_{l,null},c_{null}$ $and$ $p.c =c_{0/1},c_{E,0/1}$}
                            $p.c \gets c_{S,c,p.ic}$; \label{algo:nlmc16}
                        \ElsIf{$x.c/y.c=c_{l,C},c_{C}$ $and$ $p.c =c_{0/1},c_{E,0/1}$}
                            $p.c \gets c_{C,c}$; \label{algo:nlmc17}
                        \ElsIf{$p.c = c_j,c_{p,0/1}$ $and$ [($x.c/y.c = c_{l,p,p.ic},c_{p,p.ic}$) $or$ ($p.c=c_{null}$)] $and$ ($!\exists$ child $q$ of $p$ : $q.ic \neq p.ic$)} 
                            $p.c \gets c_{E,j},c_{E,p.ic}$; \label{algo:nlmc18}
                \EndIf
                }

            \EndIf
            \Else{ \label{algo:nlmc19}\\
                \hspace*{4.5em}Let $q$ be the first child of $p$ in the chirality order such that $q.c \neq c_{E,j}$; \label{algo:nlmc20}
                \If{$q.c = c_{S,c,0/1}$} \label{algo:nlmc21}
                    \If{$p.c=c_{null}$} \label{algo:nlmc22}
                        $p.c \gets c_{q.ic}$
                    \Else{ $nil$;} \label{algo:nlmc23}
                    \EndIf
                \ElsIf{$x.c/y.c= c_{l,p,0/1},c_{p,0/1}$ $and$ [($x.ic/y.ic = p.ic$) $or$ ($p.c=c_{C})$]} \label{algo:nlmc24}
                    \If{$p.c=q.c=c_{0/1}$ $and$ $p.ic=q.ic$} \label{algo:nlmc25}
                        $p.c \gets c_{p,p.ic}$;
                    \ElsIf{$p.c=c_{0/1},c_{p,0/1}$ $and$ $q.c=c_{0/1}$ $and$ $q.ic \neq p.ic$} \label{algo:nlmc26}
                        $p.c \gets c_{C}$;
                    \ElsIf{$p.c=c_{C}$ $and$ $q.c = c_{C,c}$} \label{algo:nlmc27}
                        $p.c \gets c_{null}$;
                    \EndIf
                \ElsIf{$x.c/y.c= c_{l,C},c_C$ $and$ $p.c=c_{0/1},c_{E,0/1}$} \label{algo:nlmc28}
                    $p.c \gets c_{C,c}$;
                \ElsIf{$x.c/y.c= c_{l,null},c_{null}$} \label{algo:nlmc29}
                    \If{$p.c=c_{C,c}$} \label{algo:nlmc30}
                        $p.c \gets c_{null}$;
                    \ElsIf{$p.c=c_{0/1},c_{E,0/1}$} \label{algo:nlmc31}
                        $p.c \gets c_{S,c,p.ic}$;
                    \EndIf

                \ElsIf{$x.c/y.c= c_{l,0/1},c_{0/1}$ $and$ $p.c=c_{S,c,0/1}$} \label{algo:nlmc32}
                    $p.c \gets c_{null}$;
                \EndIf
                }
            \EndIf
            }
            \EndIf
            \EndIf
}

\end{algorithmic}
\end{algorithm}

\begin{algorithm}[htbp]
\caption{Leader QTMC (lQTMC)} \label{algo:lmc}
\begin{algorithmic}[1]
{\footnotesize
\Require{A $leader$ particle $p$.}
\Ensure{Action to be taken by particle $p$.}
            \If{$p$ is {\cont} $and$ ($!\exists$ $x$ $\in N(p):x$ $is$ {\expd} along $(x,p)$) $and$ 
                \newline \hspace*{0.3em} ($\forall y \in N(p,C): y$ is a child of $p$, $y.c=c_{E,j}$)} \label{algo:lmc1}
                \If{$\exists$ $q\in N(p,C): q$ is a child of $p$ $and$ $\big[(p.ic \neq q.ic)$ $or$
                \newline \hspace*{2em}$(p.c=c_{l,null}$ $and$ $q.c=c_{E,0/1})\big]$} \label{algo:lmc2} 
                    \\ \hspace*{2.8em} $p$ expands along $(p,q)$; \label{algo:lmc3}
                    \If{$p.ic \neq q.ic$} $p.c \gets c_{l,C}$ \label{algo:lmc4}
                    \Else{ $nil$;} \label{algo:lmc5}
                    \EndIf
                \Else
                    {\If{$p$ is the only $leader$ $and$ $p.c = c_{l,j}$}
                        $p.c \gets c_{T,j}$; \label{algo:lmc7}               
                    \ElsIf{there are $3$ leaders $p$, $p'$, $and$ $p''$ (if one of $p'$ and $p''$ is colored $c_{l,null}$, let it be $p''$) \tab \tab} \label{algo:lmc8}
                        \If{
                            (Line \ref{algo:lmc1} is $true$ for $p'$ $and$ $p''$) $and$ 
                            (Line \ref{algo:lmc2} is $false$ for $p'$ $and$ $p''$) $and$ ($p'.c,p''.c \neq c_{l,e,0/1}$)}
               \If{$p.c=p'.c=p''.c=c_{l,j}$}
                                $p.c \gets c_{T,j}$; \label{algo:lmc10}
                            \ElsIf{$p.ic = c_{0/1}$ $and$ $p'.c=p''.c=c_{l,null}$}
                                $p.c \gets c_{T,p.ic}$; \label{algo:lmc11}
                            \ElsIf{$p.ic=p'.ic=c_{0/1}$ $and$ $p''.c=c_{l,null}$}
                                $p.c \gets c_{T,p.ic}$; \label{algo:lmc12}
                            \ElsIf{($p.ic \neq p'.ic$ $and$ $p''.c=c_{l,null}$) $or$ ($p'.ic=p''.ic \neq p.ic$)}
                                \\ \hspace*{7em} 
                                Let $q$ be $p'$ if $p''.c = c_{l,null}$, or the leader closer in the clockwise direction to $p$ \hspace*{7.5em} otherwise; \label{algo:lmc14}\\
                                \hspace*{7em} $p$ expands along $(p,q)$ and $p.c \gets c_{l,C}$; \label{algo:lmc15}

                        \EndIf
                        \EndIf
                \EndIf
                }
            \EndIf
            \Else{ \label{algo:lmc16}
            \If{$p$ is {\cont}} \label{algo:lmc17}
                \If{there is a $leader$ particle $p'$ {\expd} along $(p',p)$}
                    \If{$p'.c=c_{l,C}$ $and$ $p.c=c_{l,0/1}$}
                        $p.c \gets c_{C,c}$; \label{algo:lmc19}
                    \ElsIf{$p'.c=c_{l,null}$ $and$ $p.c=c_{C,c}$}
                        $p.c \gets c_{l,null}$; \label{algo:lmc20}
                \EndIf
                \Else \label{algo:lmc21}
                \\ \hspace*{4.4em}Let $q$ be a {\cont} particle child of $p$ such that $q.c \neq c_{E,j}$;
                \If{$p.c=c_{l,j}$ $and$ $q.c=c_{0/1}$} \label{algo:lmc23} \\ 
                    \hspace*{6em}$p$ expands along $(p,q)$; \label{algo:lmc24}
                    \If{$p.c = c_{l,null}$} \label{algo:lmc26.2}
                        $nil$;
                    \ElsIf{$p.ic \neq q.ic$} \label{algo:lmc26}
                         $p.c \gets c_{l,C}$;
                    \ElsIf{$p.ic=q.ic$} \label{algo:lmc25}
                         $p.c \gets c_{l,p,p.ic}$;
                \EndIf
            \EndIf
            \EndIf
            \Else{ \label{algo:lmc27} \\
            \hspace*{3em}
            Let $q$ be the particle such that $p$ is expanded along $(p,q)$ \label{algo:lmc28}
            \If{$p.c=c_{l,C}$ $and$ $q.c=c_{C,c}$} \label{algo:lmc29}
                $p.c \gets c_{l,null}$;
            \ElsIf{$p.c=c_{l,null}$ $and$ $q.c=c_{S,c,0/1}$} \label{algo:lmc30}
                $p.c \gets c_{l,q.ic}$;
            \ElsIf{$p.c=q.c=c_{l,null}$} \label{algo:lmc31}
                $p$ back-contracts; \label{algo:lmc31.2}
            \ElsIf{$p.c=c_{l,j},c_{l,p,0/1}$ $and$ $q.c \neq c_{S,c,0/1}$} \label{algo:lmc32}
                \If{$p.ic \neq q.ic$} \label{algo:lmc33}
                    $p.c \gets c_{l,C}$;
                \ElsIf{$q.c=c_{E,j}$ $and$ ($p.c \neq c_{l,null}$ $or$ $q.c = c_{E,null}$)} \label{algo:lmc34}
                    $p$ back-contracts $and$ $p.c \gets$ $c_{l,p.ic}$ ($c_{l,null}$ if $p.ic$ is $null$);
                \ElsIf{$p.ic = q.ic$} \label{algo:lmc35}
                    $p.c \gets c_{l,p,p.ic}$;
            \EndIf
            \EndIf
        \EndIf  
        \EndIf
        }
        }
    }

\end{algorithmic}
\end{algorithm}

\subsection{Correctness and Complexity} \label{sec:MCcorrcomplx}

In this section, we provide the correctness and complexity proofs for our Algorithm {\qtmc} and its sub-procedures nlQTMC and lQTMC reported in Algorithms \ref{algo:qtmc}, \ref{algo:nlmc} and \ref{algo:lmc}, respectively, in Section~\ref{sec:MCpseudocode}.

\begin{lemma} \label{lem:leaderphase}
    In the Leader Election phase, Algorithm {\qtmc} 
    creates a tree rooted at $1$ or $3$ leaders in at most $O(k)$ epochs.
\end{lemma}

\begin{proof}
    We just need to prove that Algorithm  {\qtmc} makes the particles execute Algorithm {\lea}
    only in the first phase of the execution, since the correctness and complexity of $O(k)$ epochs is a direct consequence of~\cite{DDDNP20} (cf. proof of Property P$3$ in Section $3$ therein, and Property P$2$, which guarantees connectivity also in the presence of pending expansions).

    If the configuration is composed of at most three mutually adjacent particles, Line \ref{qtmcthree} of QTMC is the only one executed, and no tree is needed; hence, in what follows we consider the other configurations. Any initial configuration has only non-leader {\cont} particles colored $c_0$ or $c_1$, as per Definitions~\ref{def:connected} 
    and \ref{def:mc}. Therefore, for an activated particle $p$ in the first epoch, Line \ref{algo:qtmc5} of Algorithm 
    {\qtmc} is verified; moreover, since there are no termination colors yet, for $p$ Line \ref{algo:nlmc4} of 
    {nlQTMC} is verified, which makes $p$ execute {\lea}. This will be true for any activated {\cont} particle colored $c_{0/1}$, before the election of a leader. Then, we know from 
    \cite{DDDNP20} that one, two, or three leaders are elected in at most $O(k)$ epochs, with all the non-leader particles 
    {\expd}, creating a tree rooted at the leader(s). In fact, those {\expd} particles establish a connection from each child to its father mimicking the tree structure. 
    Before any non-leader particle back-contracts, the {\cont} particles are exactly the elected leaders, which are mutually adjacent and hence all visible to each other and to their children. In case of two leaders (hence $k \geq 3$), once both are colored $c_{l,e,0/1}$, a constant number of epochs is needed to let only one leader remain (Line \ref{qtmconelead} of {\qtmc}). On the contrary, if three leaders are elected and $k \geq 4$, Line \ref{qtmconelead} is never executed: before the children back-contract, each leader sees the other two leaders {\cont}; afterwards, at least one leader has a child, which is {\cont} and visible to every leader, since the leaders are mutually adjacent. Hence, each leader always sees at least two other {\cont} particles. The configurations with $k \leq 3$ mutually adjacent particles are handled separately by Line \ref{qtmcthree} of QTMC. 
    The leader whose expansion is prevented maintains color $c_{l,e,0/1}$, and since it is now the only contracted particle in its visibility range, Line \ref{qtmcnew7} of QTMC makes it change its color to $c_{l,0/1}$.
    A leader changes its color from $c_{l,e,0/1}$ to $c_{l,0/1}$ (Lines \ref{qtmcnew6}-\ref{qtmcnew7} of QTMC) only when it is the only {\cont} particle in its visibility range, or when it sees three leaders; since children back-contract only when their father is not colored $c_{l,e,0/1}$ (Line \ref{algo:nlmc5.2} of nlQTMC), no elected leader loses its status before being colored. This requires a constant number of additional epochs.
    
    Moreover, notice that Line \ref{algo:nlmc4} of nlQTMC will not be verified anymore, since it requires {\cont} particles 
    colored $c_{0/1}$, that do not see any leader. All the non-leader particles will remain {\expd} until they back-contract for two possible reasons: $i)$ Line \ref{qtmc5} of QTMC is verified, which means 
    there are termination colors in $p$'s neighborhood or, $ii)$ Line \ref{algo:nlmc5.2} of nlQTMC is verified, i.e., 
    its father is a leader not colored $c_{l,e,0/1}$.
    It turns out that in both cases Line \ref{algo:nlmc4} of nlQTMC will not be verified.
    Moreover, notice that in QTMC, nlQTMC, and lQTMC, a 
    \emph{leader} is only a particle with a color representing its leader status (e.g., $c_{l,0/1}$, and so on).
    Therefore a 
    \emph{leader} will never be simply colored $c_{0/1}$ and thus it will actually never 
    execute {\lea} after its election and change of color (Line \ref{qtmclead} of 
    QTMC). Finally, a back-contracted child can never be recognized as an elected leader by Line \ref{qtmclead} of QTMC: in fact, it always sees its father with a $leader$ color different from $c_{l,e,0/1}$, since it back-contracted only after its father left color $c_{l,e,0/1}$ (Line \ref{algo:nlmc5.2} of nlQTMC). On the contrary, an elected leader colors itself before any leader leaves color $c_{l,e,0/1}$ (Lines \ref{qtmcnew6}-\ref{qtmcnew7} of QTMC), hence it always sees only leaders colored $c_{l,e,0/1}$, if any.
 \end{proof}

\begin{lemma} \label{lem:SMoperations}
    Each passing, cancellation, and switch operation is executed correctly by Algorithm {\qtmc} in at most 
    $2$, $8$, and $6$ epochs, respectively.
\end{lemma}

\begin{proof}
    Let us consider a time $t$ of the execution of {\qtmc} where there are no particles with termination 
    colors yet, i.e., when the three main operations are still needed. Thus if the activated particle $p$ is not a leader, Line \ref{algo:qtmc5} is verified, else if $p$ is a leader Line \ref{algo:qtmc6} is verified.
    
    \blocco{Leader}In case $p$ is a leader, we consider lQTMC. If $p$ is still {\cont}, it expands toward a {\cont} child 
    $q$ with its same initial color represented, i.e., $p.ic=q.ic$, and changes color to $c_{l,p,p.ic}$ to ``pass'' 
    the active 
    execution of the algorithm to $q$ (Line \ref{algo:lmc25}). Instead if $q$ has different initial color represented from $p$ but not 
    $null$, i.e., $p.ic \neq q.ic$, $p$ expands and changes color to $c_{l,C}$ (Lines \ref{algo:lmc4}, \ref{algo:lmc26}) to initiate the 
    cancellation. The cancellation could also be initiated with $p$ already {\expd} and, in some cases where $q$ changed initial color represented, with $p$'s previous color being a passing one (Line \ref{algo:lmc33}).
    After $q$ has changed color to $c_{C,c}$ (Line \ref{algo:nlmc28} of nlQTMC), $p$ completes the cancellation taking color $c_{l,null}$ (Line \ref{algo:lmc29}).

    Regarding the switch operation, $p$ must be {\expd} toward $q$ and colored $c_{l,null}$ to make its child $q$ initiate the switch: if $p$ is {\cont}, it expands toward $q$ maintaining its color $c_{l,null}$ (Lines \ref{algo:lmc24}-\ref{algo:lmc26.2}), or it is already {\expd} toward $q$ after a cancellation, or it expands toward a child with an ending color (Line \ref{algo:lmc3}).
    Then, once activated $p$ changes color to $c_{l,q.ic}$ (Line \ref{algo:lmc30}).

     Notice that a leader, as child of no one, 
     never initiates the switch operation, and it changes color to 
     a ``child'' one (i.e., $c_{C,c}$) only when it acts as child 
     in a cancellation with another leader (Line \ref{algo:lmc19}); in that case, 
     it is still recognized as a leader (see Section~\ref{sec:MCpseudocode}), and it 
     completes the cancellation by changing color to $c_{l,null}$ 
     (Line \ref{algo:lmc20}).
    
     In case there are three leaders elected, a leader $p$ must operate a cancellation operation (if needed) with another 
     leader $p'$, after the three of them have completed their respective Subtree Majority phase (Lines \ref{algo:lmc15}, 
     \ref{algo:lmc19}, and \ref{algo:lmc20}). If no operation is available between the leaders after the Subtree Majority 
     phase, then they can take a termination color completing their job (Lines \ref{algo:lmc10}-\ref{algo:lmc12}). If $p$ was the only elected leader, after the Subtree Majority phase, it can directly take a 
     termination color (Line \ref{algo:lmc7}).
     
    \blocco{Non-leader}If instead $p$ is not a leader we consider nlQTMC. First of all $p$ needs to have Line \ref{algo:nlmc24} 
    verified to receive the active execution of the algorithm from its father and execute the passing or the cancellation.
    Then, 
    $p$ does not change state but it simply changes color to $c_{p,p.ic}$ if the passing is needed 
    (Line \ref{algo:nlmc25}), or to $c_{C}$ if the cancellation is needed (Lines \ref{algo:nlmc13}, \ref{algo:nlmc26}). 
    
    In just one change of color the passing is over, instead the cancellation needs more back-and-forth changes of color 
    to be completed. In fact, a child particle $q$ seeing its father $p$ colored $c_{C}$ (or $c_{l,C}$ if leader) changes color to $c_{C,c}$ 
    (Lines \ref{algo:nlmc17}, \ref{algo:nlmc28}); then $p$ completes its job changing color to $c_{null}$ (Line \ref{algo:nlmc27}), and finally $q$ 
    as well changes color to $c_{null}$ (Line \ref{algo:nlmc30}).

    Instead, to execute the switch, it is the child $q$ that initiates the operation changing color to $c_{S,c,q.ic}$ (Lines \ref{algo:nlmc16}, \ref{algo:nlmc31}) upon noticing its father $p$ with a $null$ color. The father in turn, changes color to $c_{q.ic}$ (Line \ref{algo:nlmc22}), or to $c_{l,q.ic}$ if leader (Line \ref{algo:lmc30} of lQTMC), and finally to complete the switch, $q$ changes color to $c_{null}$ (Line \ref{algo:nlmc32}).
    
    \blocco{Coordination}Regarding the operations coordination between father and child, on the one hand, a leader particle operates 
    with the child where it is {\expd} toward and thus this cannot raise any ambiguity, for both father and child. On the 
    other hand, a non-leader particle operates with more than one child (if any) remaining {\expd}, thus not giving 
    visual inputs on the selection of the child. In fact, in this step chirality turns out to be essential for our strategy to establish an 
    unspoken coordination agreement between father and children. In nlQTMC, as a father, a particle $p$ 
    selects as child for the operations, particle $q$ in Line \ref{algo:nlmc12} or \ref{algo:nlmc20}, 
    depending on their respective colors. Instead as a child, $p$ understands to be the particle with which its father is executing operations if Line 
    \ref{algo:nlmc7} is verified. The two selections always identify the same child. In particular, when all the children of a father $p$ have an ending color, $p$ starts a cancellation (Line \ref{algo:nlmc12}) only if its father $z$ has a passing color representing the same color as $p$, and it selects the first child $q$ in the chirality order with $q.ic \neq p.ic$; once $p$ is colored $c_C$, its previous color is no longer visible, but it is still represented by the passing color of $z$, which is visible to the children of $p$ (at distance two): hence, at Line \ref{algo:nlmc7}, a child of $p$ recognizes to be the selected one if it is the first child of $p$ with $q.ic \neq z.ic$. Finally, a particle takes an ending color only when its father has a passing color representing its same color (or when it is $null$), hence the guards of the subsequent steps cannot be invalidated by a delayed execution.
    
    \blocco{Complexity}First, notice that the steps of an operation are executed in a handshake fashion: each step is enabled by the last color written by the partner, which does not change until the step is executed, since the partner waits for it. A step computed on an outdated view is therefore either still consistent with the current colors of the two particles involved when it is executed, or it is an expansion along an edge already taken by the other endpoint, which is blocked and has no effect on colors and states (e.g., when two leaders decide to expand toward each other, only one of them succeeds). Moreover, in any reachable configuration where the operations are not concluded, at least one particle performs a step when it is activated with an updated view (see the proof of Lemma~\ref{lem:SMflow}). Hence, each step is executed within two epochs after it becomes enabled, also when the scheduler delays the execution of the computed actions: since epochs count completed activations, the activation in progress when the step becomes enabled may be based on an earlier observation, but the following activation of the same particle observes the new configuration. Then, regarding the complexity of the operations, the passing just needs one change of color, therefore it requires at most $2$ epochs; the cancellation has $4$ changes 
    of color, thus it costs at most $8$ epochs; the switch has $3$ changes of color, thus it costs at most $6$ epochs. 
\end{proof}

\begin{lemma} \label{lem:SMflow}
Algorithm {\qtmc} correctly solves the majority consensus problem quiescently terminating under {\silbot} and {\lumi}, with chirality and the back-contraction, using a constant number of colors.
\end{lemma}

\begin{proof}
From Lemma \ref{lem:leaderphase}, we know that 
    Algorithm {\qtmc} makes any activated particle execute Algorithm {\lea} until ($i$) one or ($ii$) three 
    leaders are elected, and in the meantime a tree rooted at such leader(s) is established. Notice that each operation, once completed, preserves the difference between the number of particles representing $c_0$ and the number of particles representing $c_1$: a passing and a switch only move the represented colors along the tree, while a cancellation turns one $c_0$ and one $c_1$ into two $null$ colors. During an operation the colors of the two particles involved may temporarily not represent their values, but every started operation is eventually completed, hence we can reason on completed operations only. Moreover, no particle takes part in two operations whose steps interleave: a particle colored $c_{C,c}$ or $c_{S,c,0/1}$ does not start operations with its children; a particle executing a cancellation with a child has a father with a passing color representing its same color, which does not start operations with it; a father waits for a child colored $c_{S,c,0/1}$ to complete the switch; and a leader operates only with the particle toward which it is {\expd}. A particle may receive a request from its father (e.g., a leader starting a cancellation) while it is still completing a switch with one of its children, but it answers only after the switch is completed (Lines \ref{algo:nlmc21}-\ref{algo:nlmc23} of nlQTMC), hence the two operations are executed one after the other. Hence, the sign of such a difference never changes during the execution.

\emph{Case i)} Assume only one leader $p$ is elected. 
Once the leader is colored $c_{l,0/1}$, within two epochs each of its children back-contracts (Line \ref{algo:nlmc5.2} of nlQTMC).
Initially, the leader expands toward one {\cont} child $q$ that has no ending color (Line \ref{algo:lmc24} of lQTMC).

Within the obtained rooted tree there is always at most one passing or cancellation executed in each round occurring in the subtree rooted at $q$. The operation is initiated by the leader according to its color and the color of $q$.
Then, as we have seen in Lemma \ref{lem:SMoperations}, we have that passing and cancellation operations can only be executed by a non-leader particle $r$ if its father has a passing color and, according to chirality if its father has more children, $r$ is the first particle to react to such a case. As a consequence, particles with passing color can form a path in the tree from $p$, with only the farthest particle executing the passing operation in the current round. Hence, there cannot be other particles in the same situation. Similarly, for the cancellation operation there is a path of passing particles where the farthest one admits as active child a particle with a different initial color represented. 

Moreover, each time there is a $null$ particle as a consequence of a cancellation, its color is moved by means of switch operations toward the leaves until no more switch can be applied and the particles assume an ending color $c_{E,null}$ (Line \ref{algo:nlmc9} of nlQTMC).

It follows that, if at some point no switch nor cancellation operations get executed among all the possible paths 
starting from $q$, it means that all the particles in the subtree rooted at $q$ are either colored $c_{E,null}$ or some of 
them are colored with an ending color because all their children have an ending color as well, and there are no operations 
available between them (Line \ref{algo:nlmc18} of nlQTMC).
Since the colors used during an operation are not ending colors, at this point no operation is in progress in the subtree rooted at $q$ and, by the invariant above, that ending color establishes the majority within such a subtree plus the leader.
From there, the leader back-contracts (Line \ref{algo:lmc34} of lQTMC) and then expands toward another {\cont} child $q'$ that has no ending color.

Once all the children of the leader have been involved, it is still possible that other 
cancellation or switch operations are initiated by the leader with some child (Lines 
\ref{algo:lmc3} and \ref{algo:lmc4} of lQTMC). This again restarts a process that leads to 
push the $null$ color toward the leaves, whereas all the other particles will change 
color to $c_{0/1}$, and will subsequently get involved in passing operations after 
having executed a switch. Once the $null$ color reaches its deepest positioning in the 
subtree, i.e., the corresponding particle $s$ cannot be involved in other switch 
operations, $s$ takes the ending color $c_{E,null}$ (Line \ref{algo:nlmc18} of nlQTMC). 
From there, the particles above $s$ one by one get an ending color again as previously 
described. 

Eventually, no more operations are available between the leader and its children, and the leader itself expresses the initial majority by taking the termination color $c_{T,0/1/null}$, chosen depending on its own present color (Line \ref{algo:lmc7} of lQTMC).

\emph{Case ii)} Assume there are $3$ leaders elected in the configuration. The behavior of the particles is the same as in \emph{Case i)} but confined to each subtree rooted at each leader.

Once the $3$ leaders have their respective subtrees composed only of particles with 
ending colors, they check each other's colors to see if there are operations available 
(Line \ref{algo:lmc8} of lQTMC). The only possible operation that can be executed 
between two leaders is the cancellation, with one of 
them expanding toward another (Line \ref{algo:lmc15} of lQTMC): 
 if two leaders represent the same color, the third one expands toward the leader closer in the clockwise direction; if instead one leader is $null$, the other two expand toward each other, and only one of them succeeds
(Line \ref{algo:lmc14} of lQTMC). In fact, the switch only brings a $null$ color toward 
the leaves, hence if a leader were colored $null$ before the leaders confrontation, then all the particles in its 
subtree are colored $c_{E,null}$. The passing is not useful between two leaders since at 
this point the leaders have already interacted with all their children that have ending 
colors.
Therefore if a cancellation between leaders occurs, the leader acting as child changes its color to $c_{C,c}$ and then to $c_{l,null}$ (Lines \ref{algo:lmc19}-\ref{algo:lmc20} of lQTMC), being still recognized as a leader since it sees exactly two leaders (see Section~\ref{sec:MCpseudocode}); then, at the end of the operation, the 
{\expd} leader back-contracts (Line \ref{algo:lmc31} of lQTMC) and the leaders that are now $null$
can expand toward a non-$null$ child (if any) (Lines \ref{algo:lmc3} and \ref{algo:lmc24} of lQTMC). 
If this happens, the $null$ color is pushed toward the leaves with switch operations.

Once no more cancellation operations among leaders can be executed, the majority between the leaders expresses the majority of the initial configuration. Hence, from the leaders, this information is propagated toward the leaves by assuming a termination color $c_{T,0/1/null}$ and a {\cont} state (Lines \ref{algo:lmc10}, \ref{algo:lmc11}, and \ref{algo:lmc12} of lQTMC, and Lines \ref{qtmc5} and \ref{qtmc6} of {\qtmc}). Then, since all the particles are {\cont}, and only specific colors have been used to reach such a result, a new task can be given to the particles using different colors and with a new goal to achieve. Thus the quiescent termination is properly achieved (Line \ref{qtmc7} of {\qtmc}). 

The total number of colors used is $23$ regardless of the size of $k$, and they are presented and described in Table~\ref{tab:notation}.
\end{proof}

\begin{lemma} \label{lem:SMcomplex}
    During the execution of Algorithm {\qtmc}, the Subtree Majority phase lasts for at most $O(k^2d)$ epochs, 
    with $d$ being the maximum between $1$ and the maximum depth of the trees established during the Leader Election phase.
\end{lemma}

\begin{proof}
    We count the steps (changes of color or state) of the whole Subtree Majority phase, with one or three leaders, considering completed operations only.

    Each cancellation, including those involving a leader, turns two non-$null$ colors into $null$ ones, and $null$ colors become non-$null$ only when they are moved downward by a switch; hence, at most $\lfloor k/2 \rfloor$ cancellations occur. Let $\Psi$ be the sum of the depths of the particles colored with a $null$ color: a cancellation does not decrease $\Psi$, each switch increases $\Psi$ by exactly one, since a $null$ color moves from a father to its child, and $\Psi \leq kd$; hence, at most $kd$ switches occur.

    A non-leader particle takes a passing color only from a color $c_{0/1}$ (Line \ref{algo:nlmc25} of nlQTMC), and it gets such a color either initially or by receiving a color through a switch; hence, the passing steps of the non-leader particles are at most $k + kd$. Similarly, a leader takes a passing color only after an expansion toward a child, from a color $c_{l,0/1}$ obtained initially, by a back-contraction, or through a switch. A particle takes an ending color at most once each time it has a non-ending color, i.e., initially or after being involved in a cancellation or in a switch; hence, the ending steps are at most $k + 2(\lfloor k/2 \rfloor + kd)$. Finally, each expansion of a leader toward a child is followed by an operation with that child (a passing, a cancellation, or a switch) or by a back-contraction when the child has an ending color, and each back-contraction follows an expansion. Hence, the passing steps, the ending steps, and the expansions and back-contractions of the leaders are $O(k + kd) = O(kd)$, since $d \geq 1$. Together with the at most $4\lfloor k/2 \rfloor$ steps of the cancellations and the at most $3kd$ steps of the switches, the phase consists of $O(kd)$ steps.

    By Lemma~\ref{lem:SMoperations}, each step is executed within two epochs after it becomes enabled and, by Lemma~\ref{lem:SMflow}, until the leaders take a termination color the execution never reaches a configuration in which no particle can perform a step, i.e., in every two consecutive epochs at least one step is executed. Hence, the Subtree Majority phase lasts $O(kd)$ epochs, and in particular at most $O(k^2d)$ epochs.
\end{proof}

\begin{lemma} \label{lem:TQcomplex}
    During the execution of Algorithm {\qtmc}, the Propagation and Quiescent Termination phase lasts for at most $O(k)$ epochs.
\end{lemma}

\begin{proof}
    The first particle to take a termination color is a leader in Lines \ref{algo:lmc7}, \ref{algo:lmc10}, 
    \ref{algo:lmc11}, or \ref{algo:lmc12} of Algorithm lQTMC,  depending on the execution of the system. Then, once 
    a particle gets activated and sees a neighbor colored $c_{T,j}$, it back-contracts if 
    it was {\expd} (Line \ref{qtmc5}) and changes color to the same terminating one $c_{T,j}$ (Line \ref{qtmc6}). 
    In each subsequent epoch, at least one particle gets the termination color and back-contracts if needed, thus in at most $k$ epochs they 
    will all be colored $c_{T,j}$ and {\cont}. Then, any activated particle that is  {\cont} and colored $c_{T,j}$ sees
    all its neighbors in the same status, thus it realizes termination (Line \ref{qtmc7}).
    Notice that Line \ref{qtmcnew8} is also verified by a particle already colored $c_{T,j}$, and that the case $k=1$, where the only particle has no neighbors, is handled by Line \ref{qtmcthree}.
\end{proof}

\begin{theorem} \label{th:MCfinal}
    Algorithm {\qtmc} correctly solves the majority consensus problem quiescently terminating in at most $O(k^2d)$ epochs under {\silbot} and {\lumi}, with chirality and back-contraction, using a constant number of colors.
\end{theorem}

\begin{proof}
    If the configuration is composed of at most three mutually adjacent particles, each particle sees its own color and the colors of all the other particles; hence, by Line \ref{qtmcthree} of QTMC, within $O(1)$ epochs all the particles take the same termination color $c_{T,j}$, representing the majority color (or $null$ in case of tie), and they terminate {\cont}. Otherwise, from Lemma \ref{lem:leaderphase}, we know that starting from any initial configuration, Algorithm {\qtmc} makes the 
    particles execute Algorithm {\lea}, i.e., the Leader Election phase is executed for at most $O(k)$ epochs until one or three leaders are 
    elected. 
    
    Then, as soon as a child of the leader is activated and back-contracts (Line \ref{algo:nlmc5.2} of nlQTMC), at its next activation the leader begins the Subtree Majority phase expanding toward such a child. 
    From Lemmata \ref{lem:SMoperations} and \ref{lem:SMflow}, 
    we know that the operations in this phase are correctly executed and, by Lemma \ref{lem:SMcomplex}, they last for at most $O(k^2 d)$ epochs.
    At the end of this phase, at least one leader changes color to a termination one (i.e., $c_{T,0/1/null}$), beginning the Propagation and Quiescent Termination Phase.

    Finally, from Lemma \ref{lem:TQcomplex}, we know that this final phase lasts for at most $O(k)$ epochs, terminating with all the particles {\cont} and with the same termination color.

    Between the Leader Election phase and the Subtree Majority, 
    a constant number of epochs is needed to make the leaders change their color from $c_{l,e,0/1}$ to $c_{l,0/1}$ and all their children back-contract.

    Summing up all these values, the total contribution in terms of number of epochs of Algorithm {\qtmc} is $O(k^2d)$.
\end{proof}

\section{Conclusions} \label{sec:concl}

In this work, we initiated the study of the consensus problem under one of the weakest models for 
Programmable Matter, the {\silbot}. We empowered our model with the back-contraction capability, motivated by 
the need to create a new initial configuration with a quiescently terminating algorithm.
Since the only other work on this subject in PM relies on the 
creation of a reconfigurable circuit system and operates in synchronous rounds, we can say that our work is the first one in the 
PM context to study consensus under an asynchronous scheduler. In particular we focused on the binary consensus and on the majority consensus, 
also adapting to the {\silbot} the {\fcom} and {\lumi} models, respectively. For the binary consensus we 
first proposed a stabilizing strategy, and then we proposed a quiescently terminating solution that 
operates with the optimal number of colors in the optimal number of epochs. 
For the majority consensus, a 
much more demanding problem, we proposed a solution that operates using a constant number of colors, 
regardless of the total number of particles $k$.
It remains open to figure out the optimal number of colors for such a problem for a quiescently terminating solution, as well as finding a stabilizing resolution algorithm. Moreover, it is still open whether there exists a solution that solves the MC problem under a weaker model than {\lumi}, and/or does not need the addition of chirality while maintaining a constant number of colors.

It would also be interesting to continue the work on consensus problems in the context of programmable matter. For instance the fault tolerant version of the problem could be approached, even assuming maliciously faulty particles, i.e., Byzantine particles.

\bibliography{biblio}

\end{document}